\documentclass[11pt,letterpaper]{article}

\usepackage[T1]{fontenc}
\usepackage{lmodern}
\usepackage[margin=1in]{geometry}
\usepackage{microtype}

\usepackage{amsmath}
\usepackage{amssymb}
\usepackage{amsfonts}
\usepackage{amsthm}
\usepackage{xcolor}
\usepackage{graphicx}
\usepackage{algorithm}
\usepackage{algpseudocode}
\usepackage{url}
\usepackage{xurl}
\usepackage{xspace}
\usepackage{enumitem}
\usepackage{booktabs}
\usepackage{diagbox}
\usepackage{makecell}
\usepackage{multirow}
\usepackage{etoolbox}
\usepackage{refcount}
\usepackage{tikz}
\usetikzlibrary{decorations.pathreplacing}
\usetikzlibrary{calc}
\usepackage[font=small,labelfont=bf,skip=6pt]{caption}
\usepackage[backend=bibtex,style=alphabetic,maxbibnames=99,maxcitenames=99,giveninits=true,doi=false,isbn=false,eprint=false]{biblatex}
\definecolor{linkcolor}{RGB}{0,0,150}
\definecolor{citecolor}{RGB}{0,110,0}
\definecolor{urlcolor}{RGB}{120,0,120}
\usepackage[colorlinks=true,linkcolor=linkcolor,citecolor=citecolor,urlcolor=urlcolor]{hyperref}

\providecommand{\appendices}{\appendix}

\newcommand{\circnum}[1]{\tikz[baseline={([yshift=-0.75ex]cn.center)}]\node[circle,fill=black,text=white,inner sep=0.7pt,font=\scriptsize\bfseries](cn){#1};}

\definecolor{annred}{RGB}{170,50,50}
\definecolor{annbrown}{RGB}{150,95,40}
\definecolor{annteal}{RGB}{30,110,140}
\definecolor{anngray}{RGB}{90,90,90}
\tikzset{annlabel/.style={inner sep=1.2pt,font=\sffamily\footnotesize}}
\newcommand{\hlterm}[3]{\tikz[remember picture,baseline=(#1.base)]\node[fill=#2!14,rounded corners=1pt,inner xsep=1.5pt,inner ysep=2.2pt](#1){$\displaystyle #3$};}
\newcommand{\annup}[5][1.0em]{\tikz[remember picture,overlay]{%
  \ifstrequal{#4}{left}%
    {\node[annlabel,text=#3,anchor=south east] (#2-l) at ($(#2.north)+(0.4em,#1)$) {#5};}%
    {\node[annlabel,text=#3,anchor=south west] (#2-l) at ($(#2.north)+(-0.4em,#1)$) {#5};}%
  \draw[#3,line width=0.45pt] (#2-l.south west) -- (#2-l.south east);%
  \draw[#3,line width=0.45pt,-latex] (#2.north |- #2-l.south) -- (#2.north);}}
\newcommand{\anndown}[5][1.0em]{\tikz[remember picture,overlay]{%
  \ifstrequal{#4}{left}%
    {\node[annlabel,text=#3,anchor=north east] (#2-l) at ($(#2.south)+(0.4em,-#1)$) {#5};}%
    {\node[annlabel,text=#3,anchor=north west] (#2-l) at ($(#2.south)+(-0.4em,-#1)$) {#5};}%
  \draw[#3,line width=0.45pt] (#2-l.north west) -- (#2-l.north east);%
  \draw[#3,line width=0.45pt,-latex] (#2.south |- #2-l.north) -- (#2.south);}}

\newtheorem{lemma}{Lemma}[section]
\newtheorem{theorem}{Theorem}[section]
\theoremstyle{definition}
\newtheorem{definition}{Definition}[section]
\newtheorem{assumption}[definition]{Assumption}
\theoremstyle{plain}
\newtheorem{example}{Example}[section]%

\makeatletter
\newcommand{\ALG@ioshape}{%
  \let\ALG@listpar\par
  \parshape\@ne\dimexpr\@totalleftmargin-\leftmargin\relax\dimexpr\linewidth+\leftmargin\relax
  \def\par{\ALG@listpar\parshape\@ne\@totalleftmargin\linewidth\let\par\ALG@listpar}}
\algnewcommand{\Input}{\Statex\textbf{Input:}\ALG@ioshape\ }
\algnewcommand{\Output}{\Statex\textbf{Output:}\ALG@ioshape\ }
\algnewcommand{\PersistentState}{\Statex\textbf{State:}\ALG@ioshape\ }
\makeatother

\floatstyle{ruled}
\newfloat{interface}{t}{loi}
\floatname{interface}{Interface}

\newcommand{\mypara}[1]{\paragraph{#1.}}

\begin{document}

\title{O-MoE: Oblivious Mixture-of-Experts in Confidential LLM Inference}

\author{
  Yucheng Fu$^{1}$ \quad Tianyao Gu$^{2}$ \quad Andrew Krapivin$^{2}$ \quad Rui Zhao$^{1}$ \\
  Tingfeng Lan$^{1}$ \quad Hanshen Xiao$^{3}$ \quad Elaine Shi$^{2}$ \quad Tianhao Wang$^{1}$ \\[1.5ex]
  {\small $^{1}$University of Virginia \qquad $^{2}$Carnegie Mellon University \qquad $^{3}$Purdue University}
}
\date{}

\maketitle

\begin{abstract}
Large language models (LLMs) with Mixture-of-Experts (MoE) architectures dynamically activate a small subset of model weights to achieve high model capability at modest cost. Due to activation sparsity, offloading techniques that place the massive expert weights in CPU DRAM have emerged as a standard practice. Nevertheless, deploying MoE models with weight offloading in confidential computing platforms incurs unique leakage beyond hardware protection, which exposes the input-dependent access traces to model weights. As demonstrated by recent works, such leakage can be utilized to extract private prompts and responses.

To address this leakage, we propose O-MoE, an \underline{O}blivious inference framework for \underline{M}ixture-\underline{o}f-\underline{E}xperts models in heterogeneous CPU--GPU confidential computing. O-MoE centers on a specialized oblivious routing kernel that performs efficient byte-level indexing with SIMD vector instructions. This routing kernel is fused with the feed-forward computation, which consumes routed slices of expert weights opportunistically in cache to minimize DRAM traffic. Since loading all the experts into cache becomes costly when decoding a single token, we further adapt the square-root ORAM by reading the experts directly without materializing a stash and reusing our routing kernel for reshuffling.

We implement O-MoE and integrate it into SGLang to serve various production MoE models ($80 \text{B} \sim 400 \text{B}$), with all expert weights offloaded to a confidential VM (AMD SEV-SNP) and dense attention weights stored in a single NVIDIA H100 in its confidential computing mode. For prefilling $1024$ tokens, across all tested models, O-MoE takes $3.0 \sim 14.5$ seconds, outperforming the SGLang implementation that accesses all experts by $2.7 \sim 44\times$. It is also $59 \sim 113\times$ faster than routing with the state-of-the-art oblivious algorithm that materializes the activated experts in DRAM. For decoding a single token, O-MoE takes $0.22 \sim 0.75$ seconds for each forward pass, achieving a $2.0 \sim 3.8\times$ speedup compared to our fused routing and a $57 \sim 107\times$ speedup over SONIC, the state-of-the-art ORAM for hardware enclaves.
\end{abstract}

\section{Introduction}\label{sec:intro}

As large language models (LLMs) continue to advance in capability, individuals and enterprises are increasingly relying on cloud-based inference services for tasks including personal advice~\cite{chatterji2025people}, medical analysis~\cite{singhal2023large}, and financial data processing~\cite{wu2023bloomberggpt}. However, existing LLM services offer only limited protection for such sensitive prompts and responses. For example, a recent study found that ChatGPT, Claude, Grok, and Perplexity embed third-party trackers from Meta, Google, and TikTok that receive conversation titles, links, and, in the case of Grok, even the messages of shared conversations~\cite{leakylm2026}. In another case, the AI aggregator 302.ai left more than $144{,}000$ chat logs, including user prompts and model responses that contain personal details, in publicly accessible cloud storage~\cite{cybernews2026302ai}. More fundamentally, outsourcing inference to the cloud exposes user prompts and generated responses directly to untrusted cloud providers, thus raising severe privacy concerns.

\mypara{Confidential LLM Inference} To mitigate privacy concerns while keeping low latency for online LLM inference, confidential computing has become a practical solution adopted by providers such as Google~\cite{google2026privateaicompute}, Microsoft~\cite{russinovich2024azure}, and Anthropic~\cite{anthropic2025confidentialinference}. Specifically, confidential computing for LLMs allows a user to upload an encrypted prompt to an LLM service on the cloud. The service pipeline then runs inside a Trusted Execution Environment (TEE), which isolates the CPU, the GPU, and their memory from the cloud provider~\cite{cheng2024tdxdemystified,amd2020sevsnp,nvidia2023hcc}. Under the standard threat model of TEEs, the user's prompt, the LLM's response, and all intermediate results thus stay invisible even to the cloud provider, namely the host of the TEEs, that controls the full software stack of the server. Nevertheless, the TEE on the CPU does not hide the memory addresses that it accesses, and the host can observe them through page table walks, memory bus monitoring, or cache contention~\cite{wilke2024sevstep, li2022systematic}. Such access patterns have been shown to leak the related sensitive information in inference stages such as tokenization~\cite{hornetz2026tdxray, lee2026otro} and embedding lookups~\cite{umar2025efficient}.

\mypara{MoE Models and Weight Offloading} The Mixture-of-Experts (MoE) architecture has become a compelling design choice for modern LLMs~\cite{shazeer2017outrageously,fedus2022switch}. In this architecture, each MoE layer replaces the dense feed-forward network with many subnetworks (the experts), and a lightweight router selects a few of the most relevant experts for each token. For example, in each MoE layer of DeepSeek-V4-Flash, a token only activates $6$ out of $256$ experts (about $2.3\%$). Similar designs are adopted by many open-weight models~\cite{meta2025llama4,kimi2026k3,qwen2025qwen3,openai2025gptoss} and achieve good performance. As recently reported by Hugging Face, 18 of the 20 highest-scoring open-weight models use the MoE architecture~\cite{tazi2026moehandbook,aa2026index}. Since the experts are trained jointly with the router, each expert naturally specializes in certain kinds of tokens, such as a particular domain or particular vocabularies~\cite{dai2024deepseekmoe}.

 The inference serving design for MoE models is closely aligned with their sparse activation characteristic. That is, when the server handles only a few requests at a time~\cite{chen2025ktransformers,xue2024moe}, most forward passes only use a small fraction of the expert weights. In this case, storing all the experts in the expensive GPU memory is wasteful. To serve large models within a limited GPU memory budget, a line of work~\cite{xue2024moe,cao2025moe,kamahori2025fiddler,chen2025ktransformers,wang2026cloudslo} and mainstream inference frameworks like vLLM\footnote{\url{https://github.com/vllm-project/vllm/pull/34535}} and SGLang~\cite{zheng2024sglang}\footnote{\url{https://github.com/sgl-project/sglang/blob/main/python/sglang/srt/layers/moe/kt_ep_wrapper.py}}\refstepcounter{footnote}\label{fn:cost}\footnotetext{We take \$31k for each H100 (\url{https://www.cloudzero.com/blog/h100-gpu-cost/}) and \$44 for each GB of DDR5 server memory (\url{https://capitalandcompute.net/memory-prices/server/}), both in Q4 2026, with \$18k for each host.} have designed sophisticated mechanisms that offload the expert weights to the cheap and extensible memory on the CPU side while keeping the computation-intensive attention layers in GPU memory.

\begin{figure}[t]
  \centering
  \includegraphics[width=0.62\textwidth]{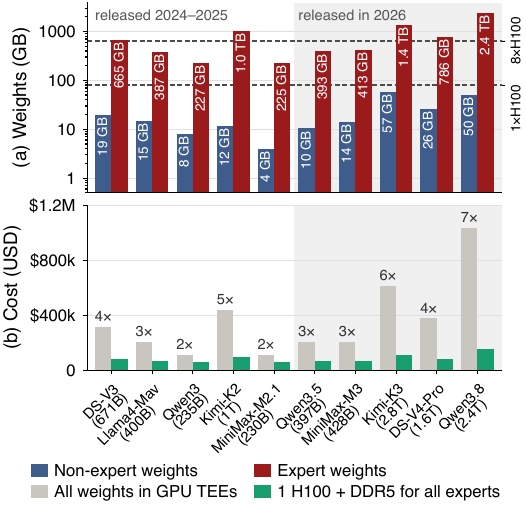}
  \caption[Weights and hardware cost of recent open-weight MoE models.]{Weights and hardware cost of recent open-weight MoE models. (a) The dashed lines mark the GPU memory of one and eight H100 GPUs. (b) The gray bars mark the costs of storing entire models using H100 GPUs of $80$\,GB with one host for every eight GPUs, whereas the green bars count one host, one H100, and the DDR5 memory for all experts.\protect\footnotemark[\getrefnumber{fn:cost}]}
  \label{fig:moe-scale}
\end{figure}

\mypara{Inference for Weight-Offloaded MoE Models in TEEs}

Deploying MoE models for confidential inference faces an even tighter GPU memory budget than in the plaintext setting, since only expensive server GPUs, such as NVIDIA's Hopper and Blackwell series~\cite{nvidia2023hcc,yin2026serialized}, provide TEE support, which rules out the cheap consumer GPUs used by plaintext offloading~\cite{wang2026cloudslo}.
{This budget matters most for dedicated confidential deployments with a few clients, e.g., a company that runs its model on the records of a hospital~\cite{russinovich2024azure}, where one H100 can run even a 400B MoE model with its weights in host memory~\cite{rinberg2026flashprove}.}
Figure~\ref{fig:moe-scale} shows the parameter scale of recent MoE models and their hardware costs on TEE platforms, where the cost gap suggests offloading expert weights to the CPU TEE's memory. However, storing experts in CPU memory introduces new security and efficiency concerns, which we make precise below.%

\subsection{Problem Setup and Challenges}\label{sec:challenges}\label{sec:setup}

\mypara{Standard Workload}
Today, given expert weights stored in CPU memory, the inference literature uses these weights in two ways. That is, one can either fetch the expert weights to the GPU for computation~\cite{xue2024moe,cao2025moe}, or directly use them on the CPU side~\cite{zheng2024sglang, chen2025ktransformers,kamahori2025fiddler,wang2026cloudslo}. Throughout this paper, we focus on the latter case called {\it CPU--GPU hybrid inference}, because it does not assume remaining space to store fetched experts in GPU memory and avoids communication on the PCIe wire between two TEE chips for passing large expert weights.

To help understand the challenges, we now describe the standard workload of CPU--GPU hybrid inference on MoE models, from the entire model down to a single MoE layer, without TEEs. At the highest level, an LLM takes a prompt as input and reads all the tokens in it at once, which is called {\it prefilling}. Then, the model keeps ``predicting the next word'' to generate tokens in the response sequentially, which is called {\it decoding}. We note that both stages can be abstracted as a forward pass across all the layers in the model, but differ in the number of input tokens $m$. Below, we provide an example to show the high-level inference process.

\begin{example}
Given a prompt ``What should I take for HIV?'', in prefilling, $m=6$ tokens are passed through the model to generate the first token in the response ``Antiretroviral''. The prefilling also caches the intermediate results of the earlier tokens for use during decoding, in memory. In the first decoding pass, the model only takes the new token of the word ``Antiretroviral'' as the input, so $m=1$. Along with the cached intermediate results of the earlier tokens, the model predicts the next token ``therapy''. Such a decoding step with $m=1$ is repeated until the model finishes its response, for example, ``Antiretroviral therapy is the standard treatment.''
\end{example}

\begin{figure}[t]
  \centering
  \includegraphics[width=\textwidth]{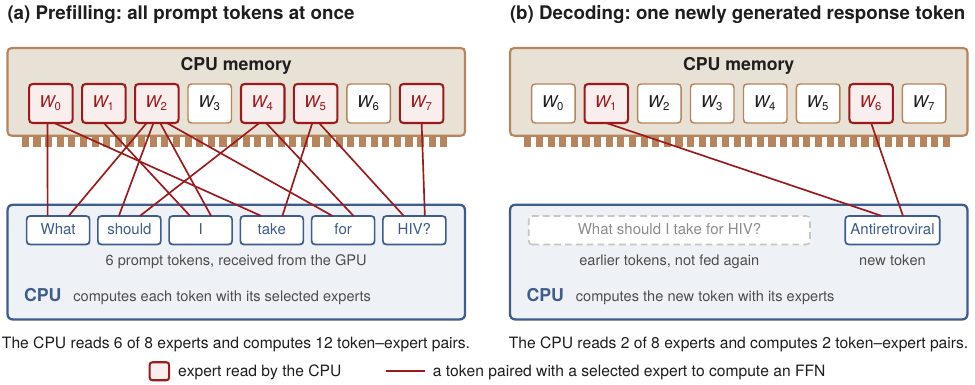}
  \caption{A toy example of one MoE layer, whose experts are all stored in the CPU memory, for the prompt ``What should I take for HIV?'' and its response ``Antiretroviral therapy is the standard treatment.'' For illustration, we treat each word as one token, and each token selects 2 of the 8 experts $W_0,\dots,W_7$ in the layer. (a) All 6 tokens in the prompt reach the layer in one forward pass, and this pass outputs the first response token ``Antiretroviral''. This is called prefilling. (b) After the model outputs ``Antiretroviral'', the next forward pass feeds only this new token to the layer rather than the whole sequence, and this pass outputs the next token ``therapy''. This is called decoding. }
  \label{fig:layer-walkthrough}
\end{figure}

In both stages, the CPU only evaluates the experts in the MoE layers, so we focus on a single MoE layer, as Figure~\ref{fig:layer-walkthrough} shows for prefilling and decoding. Such a layer has $n$ experts $W_0,\dots,W_{n-1}$, and its router selects $k$ of them for each token. Each expert is a feed-forward network ({\sf FFN})~\cite{vaswani2017attention,shazeer2020glu} with its own weights, which are several large matrices. An {\sf FFN} computation thus takes two inputs, a token and the weights of one selected expert, where the token at this point is a vector of floating-point activations. It produces an output vector after vector--matrix multiplications and other vectorized computation. In each MoE layer, the CPU (1) receives $m$ tokens from the GPU, together with the $k$ experts selected for each of them, (2) reads the weights of the selected experts from its memory and computes one {\sf FFN} for each of the $mk$ \emph{token--expert pairs}, and (3) combines the $k$ output vectors of each token into its final output vector.

When such an MoE layer is deployed in TEEs, the experts stay in the memory of the CPU TEE~\cite{amd2020sevsnp,intel2022tdxwp} and the rest of the model runs in the GPU TEE~\cite{nvidia2023hcc}. This deployment keeps the same workload as in Figure~\ref{fig:layer-walkthrough}, but replaces the CPU with a CPU TEE and the memory with encrypted memory. Even though the TEEs protect the contents of prompts, responses, and intermediate results, the access pattern in an MoE layer is data dependent.

\mypara{Leakage in Confidential Deployment}\leavevmode\ Consider an adversarial host that still aims to infer the prompts and responses while their contents are encrypted, and thus turns to the access pattern of the MoE layer. We note that step (2) above reads the $k$ experts of each token directly at their addresses in the CPU memory, and these addresses are determined by the experts that the router selects. As a result, by controlling the page tables of the CPU TEE~\cite{wilke2024sevstep}, the host can observe these accesses and extract the \emph{token--expert mapping}, namely, the experts that each token selects in every MoE layer. For example, by observing the red accesses in Figure~\ref{fig:layer-walkthrough}(a), the host learns that the sixth token of the prompt selects $W_5$ and $W_7$. Following the standard model of oblivious algorithms in TEEs~\cite{sasy2018zerotrace,mishra2018oblix,talur2026sonic}, we conservatively give the adversary the exact address of every memory access of the CPU (Section~\ref{sec:attack-sev}).

Recall that each expert in an MoE model specializes in certain topics, and thus the access pattern on experts is tied to the content of the prompt and the response~\cite{ding2025moecho, nuriyev2026expert}. Notably, a recent work, MoEcho~\cite{ding2025moecho}, infers the private attributes of patients with a $99.8\%$ success rate from the workload of each expert, and recovers $92.8\%$ of the response tokens from the experts activated in each decoding step. Although MoEcho targets non-TEE setups, the token--expert mappings above cover all the information that it uses. In Section~\ref{sec:attack-sev}, we further show that extracting them is feasible on SEV-SNP, a widely used TEE protection for AMD chips.

\mypara{Countermeasures and Challenges}\leavevmode\ Motivated by the leakage above, we want the address of every memory access of the CPU, the control flow, and the time of the layer to be independent of the token--expert mapping (formalized in Definition~\ref{def:routing-obliviousness}). Fulfilling all these requirements while matching non-oblivious efficiency is challenging. Concretely, the existing high-performance framework KTransformers (KT)~\cite{chen2025ktransformers} for MoE models can process a 1024-token prompt within only a few seconds. To avoid a significant increase in latency, an oblivious design also has to access the selected experts from hundreds of GB of expert weights within seconds. In this paper, we take KT as the insecure reference. For each selected expert, KT gathers only the tokens routed to it, and thus reads each selected expert from CPU memory once and computes exactly the $mk$ token--expert pairs. Hiding the token--expert mapping is a problem of hiding memory access patterns, which a long line of work on oblivious algorithms has studied in general~\cite{goldreich1996oram,sasy2022compaction,gu2025flexway,mavrogiannakis2025obliviator}. Thus, our first attempt is directly adopting classical solutions from this line, which all compute the same outputs as KT. We introduce the following direct baseline solutions.

\begin{itemize}[leftmargin=*]
  \item \textit{Scan-All.} The most natural solution scans all the experts for all the tokens, so that the accesses never depend on the selections. Cryptographic MoE inference uses it as the dense baseline~\cite{zhou2025cryptomoe,shen2026secmoe}, and we build it by modifying KT so that every expert gathers all the tokens rather than only those routed to it, with the results of the unselected pairs multiplied by zero. It reads each expert once, but computes $mn$ token--expert pairs rather than $mk$, which is $n/k\approx 43$ times the number of {\sf FFN}s that KT computes for DeepSeek-V4-Flash ($n=256$, $k=6$) and brings the cost back to that of a dense model.
  \item \textit{Oblivious RAM.} Oblivious RAM (ORAM) hides the address of each access by reading only $O(\log n)$ experts for it. Since all the $mk$ selections of prefilling are known in advance and the number of accesses already far exceeds the number of experts, ORAM is not suitable for prefilling. In decoding, by contrast, each step has only one token ($m=1$) that accesses $k$ of the $n$ experts, which suits ORAM. We thus compare with SONIC~\cite{talur2026sonic}, the state-of-the-art ORAM for TEEs, only in decoding. Nevertheless, SONIC targets asymptotic efficiency and pays large constant costs on every access, whereas a layer has only hundreds of experts (Section~\ref{sec:eval-single-decode}).
  \item \textit{Oblivious Expansion.} For prefilling, an oblivious algorithm can instead avoid the extra computation of Scan-All by arranging the experts in memory, so that each token reads its own $k$ experts at fixed positions. Specifically, oblivious expansion~\cite{mavrogiannakis2025obliviator,sasy2025teems} copies each expert as many times as tokens select it. Since it moves entire experts through an oblivious network of $\max(n,mk)$ slots, it reads and writes $O(mk\log(mk))$ experts in memory for a long prompt, which makes it slower than Scan-All (Section~\ref{sec:routing-alternatives}).
\end{itemize}
However, our evaluation on six MoE models of 80B to 400B parameters shows that all the above baselines suffer from large degradation in efficiency. Scan-All and Oblivious Expansion are $21\sim88\times$ and $149\sim1018\times$ slower than the insecure KT when prefilling a prompt of 8192 tokens, and SONIC is $546\sim1070\times$ slower in decoding (Section~\ref{sec:eval}). Such slowdowns are prohibitive for LLM inference, since a prompt that KT prefills in less than a minute would take minutes or even hours with these oblivious solutions.

\subsection{Results and Contributions}
In response to the above security and efficiency challenges, we propose O-MoE, an oblivious MoE inference framework for hybrid CPU--GPU TEEs. O-MoE serves as a drop-in CPU backend of SGLang~\cite{zheng2024sglang}, a widely used LLM serving framework. It fetches the expert weights from the CPU memory and executes the expert computation without revealing the token--expert mapping. Our key results and contributions are as follows.

  \mypara{Obliviousness} We formalize the token--expert mapping as the fundamental source of leakage that can be exploited by the adversary. O-MoE enforces \emph{routing obliviousness} in the CPU backend. More concretely, we ensure that its memory addresses, control flow, and execution time remain independent of expert selections. This guarantee is not limited to TEEs, but also protects plaintext CPU backends from the cache attacks of MoEcho~\cite{ding2025moecho}.

  \mypara{Efficiency} We evaluate O-MoE end to end on six open-weight MoE models at different parameter scales (80B to 400B) and weight precisions, with the experts in an AMD SEV-SNP TEE and the rest of each model in the TEE of a single H100 GPU. In both stages, O-MoE significantly outperforms the secure baselines, and narrows the latency gap to the non-oblivious KTransformers\footnote{\url{https://github.com/kvcache-ai/KTransformers}}.
  \begin{itemize}[leftmargin=*]
    \item \textit{Prefilling.} O-MoE performs the oblivious routing of small weight slices with AVX-512 instructions in CPU registers, and fuses it directly with the {\sf FFN} computation inside the CPU cache, rather than writing rearranged experts back to CPU memory as Oblivious Expansion does. As a result, O-MoE prefills a prompt of 8192 tokens in 22 to 107 seconds, achieving $3.4\sim49\times$ and $81\sim161\times$ speedups over Scan-All and Oblivious Expansion, respectively.
    \item \textit{Decoding.} Since a single token selects only $k$ experts, loading all $n$ experts into CPU cache as Scan-All does wastes most of the memory traffic. O-MoE instead adapts the square-root ORAM~\cite{goldreich1996oram} with our oblivious routing for reshuffling, so that each decoding step loads only part of the experts. As a result, O-MoE generates each output token in 0.22 to 0.75 seconds, achieving $1.9\sim4.0\times$ and $57\sim107\times$ speedups over Scan-All and SONIC, respectively.
  \end{itemize}

  \mypara{Implementation} We open-source O-MoE at \url{https://github.com/yuchengxj/Oblivious-Mixture-of-Experts}.

\section{Technical Roadmap}\label{sec:roadmap}

In this section, we give a technical overview of O-MoE. We first extract the access problem of the MoE layer from Section~\ref{sec:setup} as follows.
\begin{itemize}[leftmargin=*]
  \item \textit{Data.} There are $n$ experts $W_0,\dots,W_{n-1}$ in the CPU memory, each consisting of several large weight matrices, and $m$ tokens $\alpha_0,\dots,\alpha_{m-1}$, each a vector of floating-point activations. We write $W_i[f]$ for the $f$-th byte of $W_i$.
  \item \textit{Routing indices.} The router selects $k$ experts for each token, and we flatten all the selections into $(r_0,\dots,r_{mk-1})$, where $r_{tk+j}\in\{0,\dots,n-1\}$ is the $j$-th expert of token $\alpha_t$.
  \item \textit{Computation.} The CPU reads the selected experts from its memory and computes the $mk$ token--expert pairs
  \[
  {\sf FFN}\big(\alpha_t,\, W_{r_{tk+j}}\big), \qquad 0\le t<m,\ 0\le j<k,
  \]
  and then aggregates the $k$ output vectors of each token into its final output vector.
  \item \textit{Goal.} The leakage in Section~\ref{sec:setup} arises because the memory accesses depend on the routing indices. Our goal reverses it: the address of every memory access of the CPU, the control flow, and the time of the layer are independent of $(r_0,\dots,r_{mk-1})$, which we formalize as routing obliviousness in Definition~\ref{def:routing-obliviousness}.
\end{itemize}
Below, we overview our designs for prefilling, where $m$ is large, and for decoding, where $m=1$, using DeepSeek-V4-Flash as a running example. Each MoE layer of this model has $n=256$ experts, and each token selects $k=6$ of them. An expert takes $13.4$\,MB, whereas a token is a vector of $4096$ numbers that takes only $8$\,KB. For prefilling, we consider a prompt of $m=1024$ tokens.

\mypara{Key Component: Obliviousness with AVX-512 (Section~\ref{sec:routing})}

In the access problem above, each routing index $r_q$ selects a whole expert $W_{r_q}$, and the address of this expert is exactly what the host must not see. Oblivious Expansion serves these selections by moving whole experts through an oblivious network in CPU memory. The routing in an MoE layer, however, has an unusual shape. The table it reads from is small, with fewer than $1{,}000$ experts in all the models of Figure~\ref{fig:moe-scale}, while every entry is huge, with megabytes of weights. Our design exploits this shape with a simple observation: routing an expert is the same as routing each of its bytes with the same index. The routing across all the $mk$ indices thus breaks into independent problems, one for each byte position $f$, and we call each of them {\sf Route} with the following interface.
\[
{\sf Route}\colon (W_0[f],\dots,W_{n-1}[f]) \;\longmapsto\; (W_{r_0}[f],\dots,W_{r_{mk-1}}[f]).
\]
Here, each {\sf Route} keeps the small table of $n$ entries but shrinks every entry to only a single byte.

In the classical model of ORAM~\cite{goldreich1996oram}, and likewise in oblivious algorithms for TEEs~\cite{sasy2018zerotrace,mishra2018oblix}, the CPU holds a few registers whose content and access pattern stay hidden from the adversary, and obliviousness becomes a challenge only because the data far exceed this private memory. Our decomposition closes this gap. O-MoE stores $W_0[f],\dots,W_{n-1}[f]$ next to each other, so the $256$ bytes of our example fill only four AVX-512 registers, and the memory sees only reads of these bytes in a fixed order. {\sf Route} then runs entirely inside the registers with the AVX-512 instruction \textsc{VPERMI2B}~\cite{intel-sdm,amd-zen4-guide}. This instruction takes a table of $128$ bytes, such as $W_0[f],\dots,W_{127}[f]$, from two registers and $64$ indices $r_q$ from a third, and returns $W_{r_q}[f]$ for every index with $r_q<128$. For $n>128$, O-MoE splits the table into groups of $128$ bytes and calls \textsc{VPERMI2B} once for each group, where a mask lets each call write only the bytes whose indices fall into its group. In effect, the instruction turns the registers into a private lookup table, read at secret indices that the host never sees.

\mypara{Oblivious Routing for Prefilling (Section~\ref{sec:fusing})} With an efficient {\sf Route} in hand, the most direct way to use it is to materialize the routed experts. That is, we could run {\sf Route} for every byte position $f$, collect the bytes $W_{r_q}[f]$ of each selection $q$ into a copy of $W_{r_q}$ in CPU memory, and then run the {\sf FFN} over these $mk$ copies in a fixed order. Since this design never swaps the  experts as a whole, it already outperforms Oblivious Expansion by about an order of magnitude (Section~\ref{sec:fusing-observation}). The problem is that it still writes the $mk$ copies to memory and reads them back, which take $24$ times the memory of all the experts in our example.

To avoid materializing the experts, O-MoE fuses {\sf Route} into the {\sf FFN}, following the standard kernel fusion, where a producer hands its intermediate results to its consumer in on-chip memory like the cache rather than through lower-level CPU memory~\cite{dao2022flashattention}. Here, the producer is {\sf Route}, and the intermediate results are the routed experts. The matrix multiplications in the {\sf FFN} naturally split into small slices of the weights, and each slice is just a set $F$ of byte positions, which O-MoE routes by running {\sf Route} only for $f\in F$. Each time, O-MoE loads such a slice of all the $n$ experts from memory into the cache, where all the selections across all the tokens share it, and processes it in three steps:
\begin{enumerate}[leftmargin=*]
  \item {\it Route.} O-MoE runs {\sf Route} for every $f\in F$ inside the registers, so that each selection $q$ receives the bytes $W_{r_q}[f]$ of its own expert.
  \item {\it Multiply.} For each selection $q=tk+j$, it immediately multiplies these bytes with the matching entries of the input from token $\alpha_t$.
  \item {\it Accumulate.} It adds the products to the partial result of ${\sf FFN}(\alpha_t, W_{r_q})$, and drops the routed slice before the next one is loaded.
\end{enumerate}
A routed expert $W_{r_q}$ thus never exists entirely, in memory or in the cache. As a result, O-MoE matches the CPU memory traffic of Scan-All and the {\sf FFN} computation of KTransformers.

\mypara{ORAM for Decoding (Section~\ref{sec:oram})} In decoding, each step feeds only one token ($m=1$), which selects $k$ of the $n$ experts. The fused routing above would still read all $n$ experts in every step, which is $n/k$ times the memory traffic of KTransformers, about $43$ times in our example. With so few accesses in each step, decoding fits the classical setting of ORAM, which hides the address of each access while reading far fewer than all the experts. Since a layer holds only hundreds of experts, we adapt square-root ORAM~\cite{goldreich1996oram}, which is concretely efficient at this scale. It adds $D$ dummy experts, which have the format of an expert but never contribute to the output, and stores all the $n+D$ experts in $n+D$ memory slots in a secret random order, so the $k$ slots that a step reads look random to the host. After every $P$ steps, it reshuffles the experts into a fresh random order. O-MoE changes both parts as follows.
\begin{itemize}[leftmargin=*]
  \item {\it Reshuffle with AVX-512.} A reshuffle moves every expert to a new slot under a secret random permutation $\sigma$, which is again a routing problem with $\sigma$ in place of $(r_0,\dots,r_{mk-1})$. O-MoE thus reuses \textsc{VPERMI2B} as above: for every byte position $f$, it loads the $f$-th bytes of all the $n+D$ slots into the registers and moves each byte to its new slot inside the registers. Unlike prefilling, the reshuffle cannot be fused with the {\sf FFN}, because the slots that later steps read depend on routing indices that are not known yet. It therefore writes the shuffled experts back to CPU memory, but still never swaps the experts as a whole, which makes it concretely faster than the ordinary oblivious shuffles~\cite{sasy2022compaction,sasy2023wakson} for $n+D$ experts.
  \item {\it Stash-free access.} Square-root ORAM never reads an expert from its slot twice between reshuffles. Instead, it keeps a copy of every expert that it has read in a buffer, called the stash, and every later step scans the whole stash. O-MoE skips this copy, since the experts are read-only and the output vectors of a token are aggregated by a weighted sum. In the $i$-th step after a reshuffle, it reads $k$ slots that no earlier step has read, taking a dummy in place of an expert that an earlier step already read, and re-reads the $(i-1)k$ slots of the earlier steps. It computes an {\sf FFN} on every slot that it reads, and the unselected experts and the dummies receive zero weight, so the output stays exact.
\end{itemize}
With $P=\Theta(\sqrt{n/k})$, a decoding step reads $O(\sqrt{kn})$ experts on average rather than all $n$, at the cost of $O(\sqrt{kn})$ {\sf FFN}s rather than $k$. This trade pays off, since decoding is bound by memory traffic.

\section{Background and Problem Definition}

For an integer $n\geq 1$, we write $[n]=\{0,1,\dots,n-1\}$. We denote by $x^{k}$ the vector of $k$ copies of $x$, e.g., $0^{64}$, and write $u \,\|\, v$ for the concatenation of vectors $u$ and $v$.

\subsection{Hybrid MoE Inference}\label{sec:hybrid}\label{sec:moe}
MoE architectures exhibit high activation sparsity, lending themselves naturally to CPU--GPU hybrid inference~\cite{kamahori2025fiddler,chen2025ktransformers,xue2024moe,cao2025moe,wang2026cloudslo}. Existing systems either fetch activated expert weights to the GPU with caching, prefetching, or pipelining~\cite{xue2024moe,cao2025moe}, or evaluate offloaded experts on the CPU while exchanging only tokens and outputs~\cite{kamahori2025fiddler,chen2025ktransformers,wang2026cloudslo}. We focus on the latter approach. In dedicated deployments for a few clients, most forward passes activate only a fraction of the experts, and the amount of expert computation is modest. Evaluating these experts on the CPU is then more efficient, as it avoids moving massive expert weights across chips~\cite{kamahori2025fiddler,chen2025ktransformers,wang2026cloudslo}.

An MoE model stacks multiple layers. Below we explain the GPU and CPU computation for one layer under CPU--GPU hybrid inference. Within this layer, the MoE component contains $n$ experts, where each expert $i\in[n]$ defines a feed-forward network ({\sf FFN}) with expert weights $W_i$.

\mypara{GPU Computation} Given the hidden states $x_0,\dots,x_{m-1}$ of the $m$ tokens from the previous layer, the GPU computes
\begin{equation}\label{eq:attn}
\alpha=(\alpha_0,\dots,\alpha_{m-1})={\sf Attn}(x_0,\dots,x_{m-1}),
\end{equation}
where ${\sf Attn}$ abstracts the model-specific Transformer attention layer~\cite{vaswani2017attention}, which we treat as a black box. Let $\alpha_t$ be the $t$-th token activation input to the current MoE layer, which is a vector of dimension $d$ (we simply call it token $\alpha_t$ hereafter). A  router scores every expert for each token $\alpha_t$ and gives the indices of $k$ experts with the highest scores,
\begin{equation}\label{eq:router}
\mathcal{R}_t=(r(t,0),\dots,r(t,k-1)), \quad r(t,j)\in[n],
\end{equation}
and the router normalizes their scores into the gating values $g_{t,0},\dots,g_{t,k-1}$. The GPU then sends the tokens $\alpha$, the routing indices $\mathcal{R}$, and the gating values $g$ to the CPU.\footnote{Some models also have one or several shared experts that every token activates regardless of routing. We treat them as part of the GPU computation, since they are independent of the routing indices.}

\begin{interface}[t]
\caption{${\sf MoE}(W, \alpha, \mathcal{R}, g)$}
\label{intf:moe}
\begin{algorithmic}[1]
\Input Expert weights $W=(W_0,\dots,W_{n-1})$ and tokens $\alpha=(\alpha_0,\dots,\alpha_{m-1})$. For every token $\alpha_t$, the routing indices $\mathcal{R}_t=(r(t,0),\dots,r(t,k-1))$ of its $k$ selected experts and their gating values $g_t=(g_{t,0},\dots,g_{t,k-1})$.
\Output The outputs $o_0,\dots,o_{m-1}$,
\begin{equation}\label{algl:output_ffn}
o_t=\sum_{j\in[k]} g_{t,j}\cdot{\sf FFN}\big(\alpha_t, W_{r(t,j)}\big), \qquad t\in[m].
\end{equation}
\end{algorithmic}
\end{interface}

\mypara{CPU Computation} The CPU holds the expert weights $W=(W_0,\dots,W_{n-1})$ in its DRAM, evaluates the experts for the $m$ received tokens as specified in Interface~\ref{intf:moe}, and returns the outputs $o_0,\dots,o_{m-1}$ to the GPU to produce the input for the next layer. In mainstream MoE models, the {\sf FFN} in Interface~\ref{intf:moe} takes the following gated form~\cite{shazeer2020glu}:
\begin{equation}\label{eq:ffn}
{\sf FFN}(\alpha,W_i)=\big(\psi(\alpha W_i^{\rm gate})\odot \alpha W_i^{\rm up}\big)\,W_i^{\rm down},
\end{equation}
where the expert weights $W_i$ consist of the three matrices $W_i^{\rm gate}$, $W_i^{\rm up}$, and $W_i^{\rm down}$. The computation includes matrix multiplications, a non-linear activation function $\psi$, and an element-wise product $\odot$, with matrix multiplications forming the efficiency bottleneck and input-dependent accesses. Moreover, $m$ in Interface~\ref{intf:moe} is the prompt length in prefilling and reduces to $m=1$ during decoding~\cite{pope2023efficiently,chen2025ktransformers}.

\subsection{System and Threat Model}\label{sec:threat-model}

\begin{figure*}[t]
    \centering
    \includegraphics[width=\textwidth]{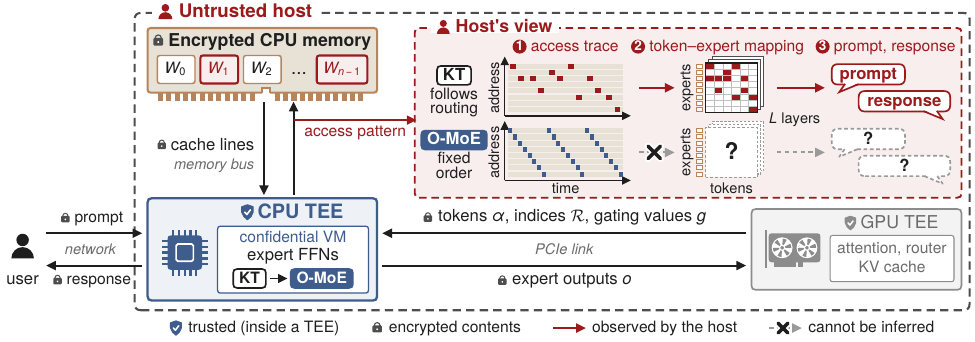}
    \caption{System workflow and information observable to the untrusted host, for one forward pass of one MoE layer. Without the TEEs and the locks, the figure shows today's standard CPU--GPU hybrid inference. The GPU TEE computes the attention block and the router, and sends the tokens $\alpha$, routing indices $\mathcal{R}$, and gating values $g$ to the CPU TEE, which computes the expert {\sf FFN}s and returns their outputs $o$. With KT, the access trace on the CPU memory follows the routing. O-MoE replaces only this expert computation, and its trace is the same for every routing.}
    \label{fig:system}
\end{figure*}

In this paper, we consider confidential LLM inference that a model owner provides to a few data owners, as in private inference~\cite{li2025privatetransformersurvey}, where the hybrid inference stack in Section~\ref{sec:hybrid} runs inside a CVM and a GPU TEE~\cite{russinovich2024azure, yin2026serialized} on an untrusted host. Like other hybrid deployments~\cite{chen2025ktransformers,xue2024moe,wang2026cloudslo}, such a system serves requests at low concurrency, e.g., one request at a time, whereas serving massive concurrency activates most experts in every step and keeps the whole model in GPUs~\cite{chen2025ktransformers}. In such a system, the expert weights are offloaded to the CPU memory, and the other weights, such as the attention weights, stay in the GPU memory. Hereafter, DRAM refers to the CPU memory and high bandwidth memory (HBM) refers to GPU memory. The system in Figure~\ref{fig:system} serves a request in three steps. (1) A user attests the CVM and sends the prompt encrypted under a session key. The prompt is decrypted, tokenized inside the CVM, and sent to the GPU TEE. (2) Each MoE layer follows the hybrid CPU--GPU inference in Section~\ref{sec:hybrid}, while the other layers, such as the embedding and dense {\sf FFN} layers, run only in the GPU TEE. (3) After generation, the output tokens are detokenized, encrypted, and returned to the user.

With the standard threat model of CVMs~\cite{amd2020sevsnp,intel2022tdxwp}, we assume an adversary controlling the host software stack, including the hypervisor. Below, we detail each hardware component and the observability.

\mypara{GPU TEE} NVIDIA's Hopper (H100) and Blackwell (B200, RTX Pro 6000) GPUs extend TEE protection to the GPU side~\cite{nvidia2023hcc}. We treat the GPU TEE as a black box and follow the threat model of NVIDIA CC mode~\cite{nvidia2023hcc,gu2026nvidiacc} without extra assumptions. Specifically, the adversary observes neither the plaintext contents nor the access patterns of protected GPU memory. Additionally, all traffic between the CPU and GPU TEEs is encrypted and authenticated~\cite{nvidia2023hcc,gu2026nvidiacc}, and its sizes are determined by the public number of tokens and the model architecture.

\mypara{CPU TEE} The confidential virtual machine (CVM) is a VM-scoped TEE. In this architecture, the hardware draws a trust boundary around the entire guest VM, so that the guest OS, its drivers, and its applications all run inside the protected domain. Two CVM designs are deployed on x86 servers: Intel TDX~\cite{intel2022tdxwp,cheng2024tdxdemystified} and AMD SEV-SNP~\cite{amd2020sevsnp,kaplan2017seves}. Unlike SGX, CVMs can hold terabytes of DRAM without the paging overheads of an enclave page cache~\cite{cheng2024tdxdemystified}. The CPU TEE encrypts and isolates the memory of the CVM, which holds the guest OS and the expert weights in DRAM.

\mypara{Leakages in CPU TEE}
While the CPU TEE encrypts CVM memory against direct plaintext inspection, page-fault controlled channels and Prime+Probe cache attacks still leak page-level and noisy cache-set-level access patterns~\cite{wilke2024sevstep}. Moreover, data-structure localization attacks can locate the victim's data structures in memory~\cite{wilke2024sevstep,hornetz2026tdxray}.
We focus on hiding the routing indices $\mathcal{R}$ from these channels in the CPU expert backend.

We treat memory ciphertext side channels~\cite{li2022systematic}, operand-dependent instruction timing~\cite{andrysco2015subnormal,vicarte2021pandora}, transient execution~\cite{vanbulck2018foreshadow}, and fault injection~\cite{murdock2020plundervolt} as orthogonal to this work. We also notice a concurrent work that identifies the access pattern leakage in the LLM's tokenizer and addresses it with ORAM techniques~\cite{lee2026otro}. This work is complementary to O-MoE.

\subsection{Our Goal: Hiding Token--Expert Mappings}\label{sec:attack-sev}

\mypara{Problem Definition} Building on Section~\ref{sec:threat-model}, we conservatively formalize the adversary's view in Assumption~\ref{asm:adversary}, which grants exact addresses rather than the page-level or cache-set-level patterns of practical attacks.%
\begin{assumption}[Adversary's View]\label{asm:adversary}
Under the host adversary, we partition the information into three categories.
\begin{itemize}[leftmargin=*]
    \item {\it Observable:} the exact address of every cache and memory access and every control-flow decision of the CPU expert backend, the overall time of every invocation of Interface~\ref{intf:moe}, and the initial DRAM layout of the experts.
    \item {\it Public:} the model architecture ($n$, $k$, $d$, the number of layers, and the weight format), the numbers of input and output tokens, which determine $m$ in every invocation of Interface~\ref{intf:moe}, and the hardware configuration.
    \item {\it Private:} the tokens $\alpha$, the routing indices $\mathcal{R}$, the gating values $g$, the outputs $o$, the contents and internal accesses of the CPU registers~\cite{kaplan2017seves}, whose values do not affect instruction time, and all GPU TEE memory contents and access patterns~\cite{nvidia2023hcc,gu2026nvidiacc}, in particular, the router computation that produces $\mathcal{R}$.
\end{itemize}
\end{assumption}
\mypara{Non-Oblivious Implementation} Consider KTransformers~\cite{chen2025ktransformers}, the hybrid backend of SGLang~\cite{zheng2024sglang}.  It spawns one CPU task for each activated expert $i$ and gathers the tokens $\{\alpha_t\mid i\in\mathcal{R}_t\}$ to evaluate {\sf FFN}s. Its memory accesses thus expose the token--expert mapping $\{(t,\mathcal{R}_t)\}$. MoEcho~\cite{ding2025moecho} has shown in non-TEE settings that routing traces suffice to infer prompts and reconstruct responses, even from coarser statistics. Together, they form a leakage chain:
\begin{equation}\label{eq:leakage-chain}
\text{Accesses} \Rightarrow \{(t,\mathcal{R}_t)\} \Rightarrow \text{Prompts \& responses}.
\end{equation}

\mypara{Deriving Token--Expert Mapping in SEV-SNP} With MoEcho~\cite{ding2025moecho} substantiating the second arrow of Equation~(\ref{eq:leakage-chain}),  we show that the first arrow is feasible inside a real CVM. Specifically, we deploy KTransformers~\cite{chen2025ktransformers} inside an AMD SEV-SNP CVM and track the page faults of its gather with SEV-Step~\cite{wilke2024sevstep}. We demonstrate that the token--expert mapping of an MoE layer can be extracted from these page faults, although they only reveal pages rather than the exact addresses in Assumption~\ref{asm:adversary}, and the same procedure can be extended to every layer of a forward pass. We defer the detailed attack setup, techniques, and results to Appendix~\ref{app:side-attack}.

\mypara{Security Goal} To break the leakage chain in Equation~(\ref{eq:leakage-chain}) at its source, we require implementations of Interface~\ref{intf:moe} to hide $\mathcal{R}$ from  the observable traces in Assumption~\ref{asm:adversary}.

\begin{definition}[Routing Obliviousness]
\label{def:routing-obliviousness}
Let $\mathsf{Trace}(\vec{\mathcal{X}})$ be the sequence of memory addresses accessed, control-flow decisions made, and invocation times taken by an implementation of Interface~\ref{intf:moe} over a sequence of invocations, where $\vec{\mathcal{X}}=(\mathcal{X}^{(1)},\mathcal{X}^{(2)},\dots)$ collects their inputs $\mathcal{X}^{(i)}=(W^{(i)},\alpha^{(i)},\mathcal{R}^{(i)},g^{(i)})$. We say that the implementation is routing-oblivious if, for fixed public parameters $n,k$, model architecture, and numbers of tokens $(m^{(1)},m^{(2)},\dots)$ of the invocations, any two input sequences $\vec{\mathcal{X}}$ and $\vec{\mathcal{X}}'$ induce identically distributed traces:
\[
\mathsf{Trace}(\vec{\mathcal{X}})
\overset{d}{=}
\mathsf{Trace}(\vec{\mathcal{X}}'),
\]%
where the distributions are over its internal randomness.
\end{definition}

\section{A New Primitive: Oblivious Expert Routing}\label{sec:routing}

\subsection{Naive Approaches}\label{sec:routing-alternatives}
To hide the routing indices $\mathcal{R}$ in Interface~\ref{intf:moe} and satisfy Definition~\ref{def:routing-obliviousness}, we discuss two direct designs.

\mypara{Scan-All} The non-oblivious KTransformers (KT)~\cite{chen2025ktransformers} starts one task for each selected expert, and this task gathers only the tokens routed to the expert. Scan-All, the dense baseline of cryptographic MoE inference~\cite{zhou2025cryptomoe,shen2026secmoe}, instead starts the tasks of KT for all the experts and unconditionally gathers all tokens in each task for {\sf FFN} computations. During aggregation, the {\sf FFN} results of the dummy token--expert pairs are multiplied by zero.  As a result, it reads each of the $n$ experts from DRAM only once and computes $mn$ {\sf FFN}s (every possible pair of token and expert), which brings the workload of MoE models back to that of dense models.

\mypara{Oblivious Expansion} To avoid redundant {\sf FFN}s in Scan-All, we can apply state-of-the-art oblivious expansion~\cite{mavrogiannakis2025obliviator,sasy2025teems} to duplicate the $n$ experts into the $mk$ selected blocks and produce the routed array $B$ without revealing $\mathcal{R}$:
\begin{equation}\label{eq:route-def}
B_{tk+j} = W_{r(t,j)}, \qquad t\in[m],\ j\in[k].
\end{equation}
Each token $\alpha_t$ then deterministically reads its $k$ blocks from $B$ during the ${\sf FFN}$ computation, which evaluates only $mk$ {\sf FFN}s. However, Oblivious Expansion is even slower than Scan-All according to our measurement (Section~\ref{sec:eval-prefill}).

\begin{figure}[t]
  \centering
  \includegraphics[width=0.62\textwidth]{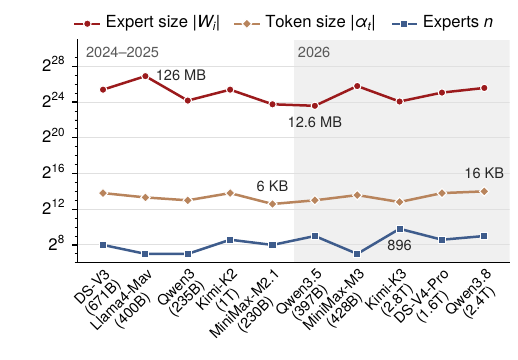}
  \caption{Routed experts in a layer, size of an expert in its lowest released precision, and size of a token in BF16, for the models of Figure~\ref{fig:moe-scale}.}
  \label{fig:moe-blocks}
\end{figure}

\mypara{Key Characteristics}  We summarize the key properties of the MoE models in Figure~\ref{fig:moe-blocks} as follows: (1)~each layer has fewer than $1{,}000$ experts ($n$), (2)~each expert takes megabytes, up to $126$\,MB, whereas a token is at most $16$\,KB, and (3)~the number of tokens $m$ can reach thousands in prefilling. These properties suggest that the oblivious routing in MoE models is a rather special problem, where general oblivious algorithms~\cite{gu2025flexway,sasy2022compaction,mavrogiannakis2025obliviator,sasy2025teems} (such as Oblivious Expansion) completely lose their advantage to the constant costs and DRAM traffic of moving whole expert blocks.

\begin{algorithm}[t]
\caption{${\sf Route}(w, \bar{r})$}
\label{alg:route-kernel}
\begin{algorithmic}[1]
\Input $n$ bytes $w=(w_0,\ldots,w_{n-1})$ and $p$ indices $\bar{r}=(\bar{r}_0,\dots,\bar{r}_{p-1})$ with $\bar{r}_q\in[n]$.
\Output $\tilde{w}=(\tilde{w}_0,\dots,\tilde{w}_{p-1})$ with $\tilde{w}_q=w_{\bar{r}_q}$.
\Statex {\it // Pad $w$ and $\bar{r}$ with public values.}
\State $n' \gets 128\lceil n/128\rceil$, $p' \gets 64\lceil p/64\rceil$\label{alg:rk-pad-begin}
\State $w \gets w \,\|\, 0^{n'-n}$, $\bar{r} \gets \bar{r} \,\|\, 0^{p'-p}$\label{alg:rk-pad-end}
\Statex {\it // Denote $w^{(c)}=(w_{128c},\dots,w_{128c+127})$.}
\For{$s \gets 0$ \textbf{to} $p'/64-1$}\label{alg:rk-outer}
\Statex \hspace{\algorithmicindent}{\it // Split each index into a group and an offset.}
    \For{$q \gets 0$ \textbf{to} $63$}\label{alg:rk-split-begin}
        \State $a_q \gets \lfloor\bar{r}_{64s+q}/128\rfloor$
        \State $\ell_q \gets \bar{r}_{64s+q} \bmod 128$
    \EndFor
    \State ${\bf Reg}_{a} \gets (a_0,\dots,a_{63})$\label{alg:rk-split-end}
    \For{$c \gets 0$ \textbf{to} $n'/128-1$}
\Statex \hspace{\algorithmicindent}\hspace{\algorithmicindent}{\it // ${\bf K}_c[q]=1$ if $a_q=c$, else $0$.}
        \State ${\bf K}_c \gets \textsc{VPCMPEQB}({\bf Reg}_{a}, c^{64})$\label{alg:rk-cmp}
    \EndFor
    \State ${\bf Reg}_{o} \gets (\ell_0,\dots,\ell_{63})$\label{alg:rk-init}
    \For{$c \gets 0$ \textbf{to} $n'/128-1$}
        \State ${\bf Reg}_1 \gets (w^{(c)}_0,\dots,w^{(c)}_{63})$\label{alg:rk-load}
        \State ${\bf Reg}_2 \gets (w^{(c)}_{64},\dots,w^{(c)}_{127})$
\Statex \hspace{\algorithmicindent}\hspace{\algorithmicindent}{\it // ${\bf Reg}_o[q]\gets w^{(c)}_{{\bf Reg}_o[q]}$ if ${\bf K}_c[q]=1$.}
        \State \textsc{VPERMI2B}$({\bf Reg}_{o}\{{\bf K}_c\}, {\bf Reg}_1, {\bf Reg}_2)$\label{alg:rk-perm}
    \EndFor
    \State $(\tilde{w}_{64s},\dots,\tilde{w}_{64s+63}) \gets {\bf Reg}_{o}$\label{alg:rk-store}
\EndFor
\State $\tilde{w} \gets (\tilde{w}_0,\dots,\tilde{w}_{p-1})$\label{alg:rk-trim}
\end{algorithmic}
\end{algorithm}

\subsection{Routing Kernel}\label{sec:routing-kernel}
\mypara{Routing Decomposition}
To avoid swapping large expert blocks in DRAM, our first step is decomposing each expert $W_i$ into bytes. At initialization, we arrange the experts into a byte-major layout in DRAM:
\[
\underbrace{W_0[0],\,\ldots,\,W_{n-1}[0]}_{\text{1st byte of all experts}},\,\ldots,\,
\underbrace{W_0[b-1],\,\ldots,\,W_{n-1}[b-1]}_{\text{$b$-th byte of all experts}},
\]
where $b$ is the number of bytes in each expert. Thus, $B$ in Equation~(\ref{eq:route-def}) satisfies $B_{tk+j}[f] = W_{r(t,j)}[f]$ for every byte $f\in[b]$. Since each output byte depends on a single index, the bytes at each position $f$ can be routed in segments. We invoke the ${\sf Route}$ in Algorithm~\ref{alg:route-kernel}  for each segment $s$:
\begin{align*}
&\big(B_{sp}[f],\ldots,B_{sp+p-1}[f]\big) \\*
&\quad= {\sf Route}\big(\underbrace{W_0[f],\ldots,W_{n-1}[f]}_{w},\ \underbrace{r_{sp},\ldots,r_{sp+p-1}}_{\bar{r}}\big),
\end{align*}
where we flatten the indices into $(r_0,\dots,r_{mk-1})$ with $r_{tk+j}=r(t,j)$ and split them into segments $s\in[\lceil mk/p\rceil]$ of at most $p$ indices. This reduces Equation~(\ref{eq:route-def}) to $b \cdot \lceil mk/p\rceil$ subproblems over $n$ bytes and $p$ indices. Unlike caches and DRAM, CPU registers act as unobservable private memory in ORAM and TEE models~\cite{goldreich1996oram,sasy2018zerotrace,lee2026otro}, so computation inside them reveals no access pattern.  Prior TEE systems such as ZeroTrace~\cite{sasy2018zerotrace} and Oblix~\cite{mishra2018oblix} use the registers to select one item at a time with \textsc{CMOV} over a linear scan of all the candidates. Under the byte-major layout, O-MoE instead holds 128 candidate bytes in two registers and selects 64 of them with a single \textsc{VPERMI2B}.
Algorithm~\ref{alg:route-kernel} partitions the $n$ bytes and $p$ indices into chunks that fit in AVX-512 registers, confining index comparisons and byte selection to vector instructions.

\mypara{Algorithm Description} We now explain the intuition behind ${\sf Route}$ in Algorithm~\ref{alg:route-kernel}. It first splits $w$ into groups of 128 bytes and visits these groups one by one. In each visit, it fills only the output positions whose target bytes lie in the current group, so that every position holds its target byte after all the groups are visited. Moreover, the outer loop in Line~\ref{alg:rk-outer} processes 64 indices at a time, which are independent by the routing decomposition above. We thus explain one iteration and write $\bar{r}_q$ for its $q$-th index.

\begin{figure}[t]
    \centering
    \includegraphics[width=0.62\textwidth]{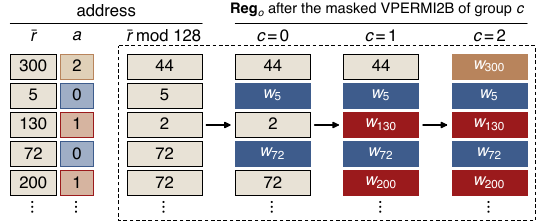}
    \caption{An example of Lines~\ref{alg:rk-init} to \ref{alg:rk-perm} in Algorithm~\ref{alg:route-kernel} with $n=384$ bytes in three groups, where each row is one of the 64 positions of ${\bf Reg}_o$. The masked \textsc{VPERMI2B} of group $c$ writes only the rows with $a=c$, which are the new solid blocks in each column, and the other rows keep their values. After group $c=2$, ${\bf Reg}_o$ holds $w_{\bar{r}}$ in every row.}
    \label{fig:route-kernel}
\end{figure}

To locate the target byte of each index, Lines~\ref{alg:rk-split-begin}--\ref{alg:rk-split-end} split $\bar{r}_q$ into its group number $a_q$ and its offset $\ell_q$ inside the group, both of which fit in one byte:
\begin{equation}\label{eq:index-split}
\bar{r}_q = 128\,a_q + \ell_q \;\Rightarrow\; w_{\bar{r}_q} = w^{(a_q)}_{\ell_q}.
\end{equation}
Then, for each group $c$, the two AVX-512 instructions work as follows. In Line~\ref{alg:rk-cmp}, \textsc{VPCMPEQB} compares the 64 group numbers in ${\bf Reg}_a$ with $c$, and sets the $q$-th bit of the opmask register ${\bf K}_c$ to $1$ if and only if $a_q=c$. In Line~\ref{alg:rk-perm}, \textsc{VPERMI2B} treats ${\bf Reg}_1$ and ${\bf Reg}_2$ as a table of the 128 bytes in $w^{(c)}$, and replaces each byte of ${\bf Reg}_o$ by the table entry that it points to, only at the positions enabled by ${\bf K}_c$:
\begin{equation}\label{eq:rk-update}
{\bf Reg}_o[q] \gets \begin{cases} w^{(c)}_{{\bf Reg}_o[q]}, & \text{if } {\bf K}_c[q]=1,\\ {\bf Reg}_o[q], & \text{otherwise}. \end{cases}
\end{equation}
Since ${\bf Reg}_o$ starts with the offsets in Line~\ref{alg:rk-init} and every index has exactly one group number, position $q$ still holds $\ell_q$ when $c=a_q$, and it is overwritten only in this visit. Therefore, after the loop, position $q$ holds $w^{(a_q)}_{\ell_q}=w_{\bar{r}_q}$ by Equation~(\ref{eq:index-split}), as illustrated in Figure~\ref{fig:route-kernel}.

Algorithm~\ref{alg:route-kernel} runs $\lceil p/64\rceil \cdot\lceil n/128\rceil$ masked \textsc{VPERMI2B} instructions, each taking only a few CPU cycles~\cite{abel2019uops}, and reuses the offsets and opmasks across byte positions. Lemma~\ref{lem:route-oblivious} states its obliviousness even when the offsets and opmasks spill, with the proof in Appendix~\ref{app:proof-route}.%

\begin{lemma}[Obliviousness of Algorithm~\ref{alg:route-kernel}]\label{lem:route-oblivious}
Under Assumption~\ref{asm:adversary}, the memory access patterns and the control flow of Algorithm~\ref{alg:route-kernel} are deterministic and depend only on $n$ and $p$, but not on the contents of $w$ and $\bar{r}$.
\end{lemma}

\mypara{Remark on AVX Instructions} The routing indices steer the data movement of Algorithm~\ref{alg:route-kernel} only through \textsc{VPCMPEQB} and \textsc{VPERMI2B}. We now remark on two points of these instructions: the availability and the timing. First, \textsc{VPCMPEQB} and \textsc{VPERMI2B} are generally available on cloud-based CVMs. They belong to the AVX-512BW and AVX-512 VBMI extensions~\cite{intel-sdm}, which AMD EPYC processors have supported since Zen~4~\cite{amd-zen4-guide} and Intel Xeon processors since Sapphire Rapids, the first generation with TDX~\cite{cheng2024tdxdemystified}. The recent CVM platforms of both vendors all provide them, including the SEV-SNP server in our evaluation. Second, besides the access patterns, the registers are private in Assumption~\ref{asm:adversary} only if their values do not affect instruction time, which does not hold for some instructions~\cite{andrysco2015subnormal,vicarte2021pandora}. We test the two instructions inside our SEV-SNP guest and detect no dependence of their timing on the routing indices: under each of 294 patterns of indices, their median running time stays within $0.15\%$ of the overall median, which is about the resolution of the timer (Appendix~\ref{app:constant-time}).

\section{Prefilling: Fusing Oblivious Routing into FFN}\label{sec:fusing}

Kernel fusion in ML systems merges a producer operator with its consumer to keep intermediate results in on-chip memory rather than DRAM~\cite{dao2022flashattention}. In this section, we describe our new fusion of ${\sf Route}$ and ${\sf FFN}$ to address the traffic bottleneck specific to oblivious MoE inference.

\subsection{Limitations of Materializing Routed Experts}\label{sec:fusing-observation}
\begin{figure}[t]
\centering
\includegraphics[width=0.62\textwidth]{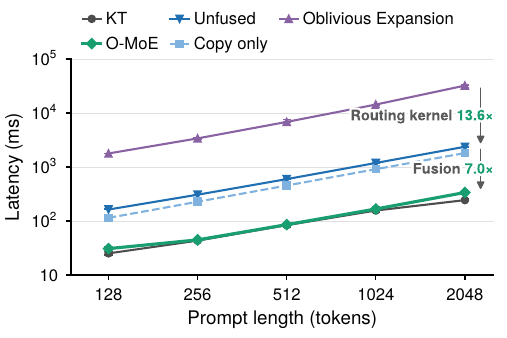}
\caption{Materialization cost for one DeepSeek-V4-Flash MoE layer (MXFP4; $n=256$, $k=6$) with routing from Wikipedia prompts, as the median over five runs in the SEV-SNP guest. Arrows give the gains of the routing kernel and the fusion at 2048 tokens.}
\label{fig:direct-vs-fuse}
\end{figure}

By replacing the oblivious expansion~\cite{mavrogiannakis2025obliviator,sasy2025teems} with calls of ${\sf Route}(w, \bar{r})$, we can produce $B$ more efficiently. To do so, we invoke ${\sf Route}(W_0[f],\dots,W_{n-1}[f],\bar{r})$ for every byte $f\in[b]$ and group the $b$ routed bytes of each routing index $r(t,j)$ into a contiguous block of $B$ in DRAM. We refer to this implementation as \emph{Unfused}, which serves as a baseline for O-MoE. We also include \emph{Copy only}, which copies the selected experts into $B$ without hiding the routing, as a reference for materializing $B$. In Figure~\ref{fig:direct-vs-fuse}, we compare three baselines with KT and O-MoE.

As shown in Figure~\ref{fig:direct-vs-fuse}, Unfused is about an order of magnitude faster than Oblivious Expansion and already close to Copy only. This is because Unfused never swaps the expert blocks in DRAM, but only reads the $n$ experts once for routing and writes the $mk$ routed experts into $B$. Nevertheless, it remains several times slower than O-MoE, since writing the $mk$ routed experts to DRAM and loading them again for the {\sf FFN} dominate its runtime.

\subsection{Cache-Friendly Fusion}\label{sec:fusing-schedule}

\mypara{Intuition}
The principle of our fusion is to reduce CPU--DRAM traffic by gradually producing a small slice of $B$ in Equation~(\ref{eq:route-def}), rather than materializing the entire array $B$ in DRAM. Each slice is then consumed in cache by a part of the {\sf FFN} computation before the next slice is produced. This is possible because a vector--matrix product adds up one term for each row of the weights. Thus, a slice of rows only contributes a partial sum to the output, and the slices can be routed and multiplied one after another.%

\begin{figure*}[t]
\centering
\includegraphics[width=\textwidth]{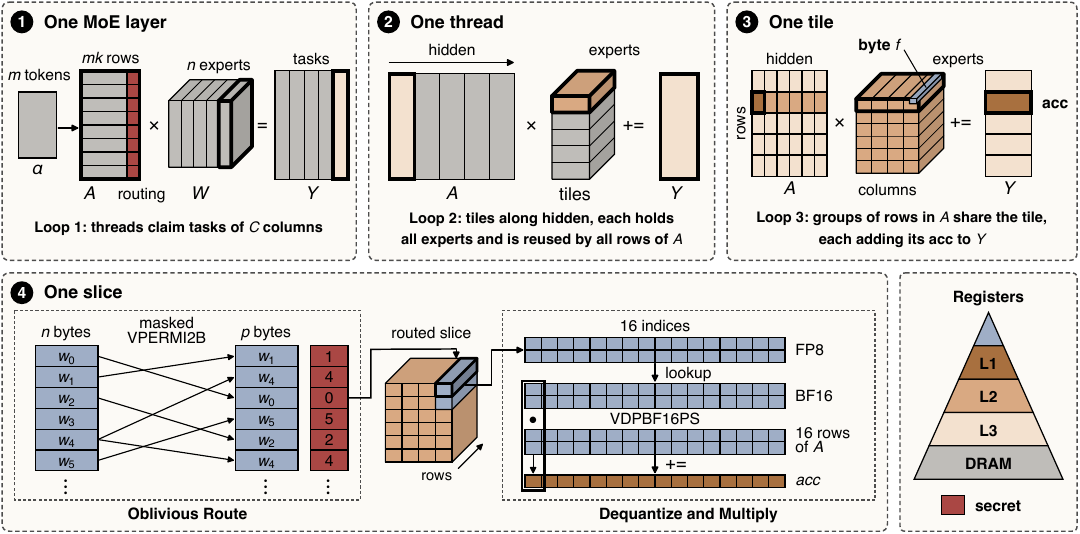}
\caption{Dataflow of one projection in O-MoE, from one MoE layer down to one \textsc{VDPBF16PS}. In each panel, bold borders mark the inputs and outputs of the inner loop that the next panel expands, and the color of each block marks its intended memory level, which the hardware does not guarantee.}
\label{fig:fusion}
\end{figure*}

Recall that the {\sf FFN} in Equation~(\ref{eq:ffn}) consists of three vector--matrix multiplications of the same form. In the rest of this section, we abuse $W_i$ to denote one of $W_i^{\rm gate}$, $W_i^{\rm up}$, or $W_i^{\rm down}$, and call its multiplication a projection. As shown in Figure~\ref{fig:fusion} (\circnum{1}), we organize the projection inputs as a matrix $A$ of $mk$ rows, and mark the experts that it multiplies:\[
A = \big(\underbrace{\underset{r(0,0)}{\alpha_{0}},\ldots,\underset{r(0,k-1)}{\alpha_{0}}}_{\text{token } 0},\ldots,\underbrace{\underset{r(m-1,0)}{\alpha_{m-1}},\ldots,\underset{r(m-1,k-1)}{\alpha_{m-1}}}_{\text{token } m-1}\big)^{\top}.
\]
Thus, $A$ repeats each token $k$ times, once for each expert. The projection computes $Y_{tk+j}=\alpha_t W_{r(t,j)}$ for each row of $A$.

In Algorithm~\ref{alg:projection}, we compute the projection with four nested loops, and each panel of Figure~\ref{fig:fusion} zooms into one of them. From the outermost loop inward, O-MoE splits the work into tasks of $C$ columns (\circnum{1}), tiles of $h$ rows (\circnum{2}), groups of $p$ rows of $A$ (\circnum{3}), and slices of $\hat{d}$ rows (\circnum{4}). Each loop narrows the part of the weights that a thread works on, until a slice of all $n$ experts is small enough to be routed and consumed in the cache. All four step sizes are public and fixed for a platform. Below, we explain what each loop does and why O-MoE needs it, using the FP8 experts of DeepSeek-V4-Flash-Base as the running example, where $C=32$, $h=128$, $p=256$, and $\hat{d}=16$ (Table~\ref{tab:fusion-params}).

\begin{algorithm}[t]
\caption{${\sf FusedProjection}(W,A,\mathcal{R})$}
\label{alg:projection}
\begin{algorithmic}[1]
\Input Expert weights $W$ and scales $S$, input rows $A$, routing indices $\mathcal{R}$; public $C,h,p,\hat d$.
\Output Projection outputs $Y_{tk+j}=A_{tk+j}W_{r(t,j)}$.
\For{each $C$-column task $J$ \textbf{in parallel}} \Comment{\circnum{1}}
    \State $Y[:,J]\gets 0^{mk\times C}$
    \For{each $h$-row tile $H$} \Comment{\circnum{2}}
        \For{each group $Q$ of $p$ input rows} \Comment{\circnum{3}}
            \State $\bar r\gets\mathcal{R}[Q]$, ${\it acc}\gets 0^{p\times C}$
            \State $\tilde S\gets{\sf Route}((S_i[H,J])_{i\in[n]},\bar r)$\label{alg:proj-scale-route}
            \For{each $\hat d$-row slice $I$ of $H$} \Comment{\circnum{4}}
                \State $\hat W\gets(W_i[I,J])_{i\in[n]}$, $\hat A\gets A[Q,I]$
                \State ${\sf FusedSlice}(\hat W,\hat A,\bar r,{\it acc})$ \Comment{App.~\ref{app:fused-slice}}
            \EndFor
            \State $Y[Q,J]\mathrel{+}=\tilde S\odot{\it acc}$ \Comment{each slice for MXFP4}\label{alg:proj-scale-mul}
        \EndFor
    \EndFor
\EndFor
\end{algorithmic}
\end{algorithm}

\mypara{\texorpdfstring{\protect\circnum{1}}{(1)} Tasks of Columns} Each column of the output $Y_{tk+j}$ only depends on the row $A_{tk+j}$ and the same column of $W_{r(t,j)}$. Thus, O-MoE splits the columns of the weights into tasks of $C$ columns, and every CPU thread repeatedly claims the next unfinished task in the order of the columns. A task computes its $C$ columns of the output for all the $mk$ rows of $A$, which form a $Y$ block:
\begin{equation*}
\rule{0pt}{4.8em}
\underbrace{\begin{bmatrix} Y_{0}\\ Y_{1}\\ \vdots\\ Y_{mk-1}\end{bmatrix}}_{Y\text{ block}}
=\begin{bmatrix}
\hlterm{flA}{annteal}{A_{0}}\,\hlterm{flW}{annred}{W_{r(0,0)}}\\
A_{1}\,W_{r(0,1)}\\
\vdots\\
A_{mk-1}\,W_{r(m-1,k-1)}
\end{bmatrix},
\annup{flA}{annteal}{left}{row 0 of $A$, i.e., token $\alpha_0$}
\annup{flW}{annred}{right}{$C$ columns of the first expert that $\alpha_0$ selects}
\end{equation*}
where $W_i$ now denotes the $C$ columns of expert $i$ in the task. Since the routing indices are secret, the task cannot read only the selected experts, and it reads the $C$ columns of all $n$ experts. As a result, every task does the same work regardless of which experts the tokens select, which we return to at the end of this section.

\mypara{\texorpdfstring{\protect\circnum{2}}{(2)} Tiles of Rows} As a task still covers every row of the weights, routing all of them at once would produce the routed weights of all $mk$ rows of $A$, and writing these weights back to DRAM is exactly the cost of Unfused in Section~\ref{sec:fusing-observation}. To avoid it, O-MoE splits each dot product along the rows of the weights. For row $A_{tk+j}$ and output column $c$,
\begin{equation*}
\rule[-3.8em]{0pt}{7.4em}
\hlterm{flY}{anngray}{Y_{tk+j}[c]}
=\hlterm{flH}{annbrown}{\sum_{\text{tiles }H}}\;
\hlterm{flI}{annteal}{\sum_{\text{slices }I\subseteq H}}\;
A_{tk+j}[I]\cdot\hlterm{flS}{annred}{W_{r(t,j)}[I,c]},
\annup{flY}{anngray}{left}{one FP32 value in the $Y$ block}
\annup{flH}{annbrown}{right}{Loop 2: $h$ rows of all $n$ experts at a time}
\anndown{flI}{annteal}{left}{Loop 4: $\hat d$ rows at a time, routed in registers}
\anndown{flS}{annred}{right}{weights of a secret expert, selected by {\sf Route}}
\end{equation*}
where a tile $H$ is a range of $h$ consecutive rows of the weights, a slice $I$ is a range of $\hat{d}$ consecutive rows in a tile, and $[I]$ and $[I,c]$ keep the entries in these rows. Hence, each tile only adds a partial sum to every entry of the $Y$ block, and the thread can process the tiles of its task one after another. A tile holds $h$ rows of the $C$ columns of all $n$ experts, e.g., 1\,MiB in our running example, and the thread reads it from DRAM once. Meanwhile, the $Y$ block keeps only one FP32 value, i.e., 4 bytes, for each row of $A$ and each column, whereas the routed weights of the same row and column would take one byte for every row of the weights in FP8. Thus, the $Y$ block is the only intermediate result of O-MoE that grows with the number of tokens $m$. It stays in the L3 cache for short prompts and spills to DRAM for long ones, which we measure in Section~\ref{sec:eval-breakdown}. We set $h$ to a multiple of the rows that share one quantization scale, e.g., 128 rows in FP8~\cite{deepseek2024v3}, so that the partial sums of a tile only need to be scaled once.

\mypara{\texorpdfstring{\protect\circnum{3}}{(3)} Groups of Rows in \texorpdfstring{$A$}{A}} Inside a tile, O-MoE aims to let all the $mk$ rows of $A$ reuse the tile from the cache. However, the routed weights grow with the number of rows of $A$ that they serve, so routing a slice for all $mk$ rows at once would overflow the L2 cache for long prompts. Thus, O-MoE goes through the rows of $A$ in groups of $p$, where $p$ is a multiple of 64, since a register holds 64 routed bytes. Each group keeps its own accumulators ${\it acc}$, i.e., $p\times C$ FP32 values, which collect the products of the group over all the slices of the tile and are then added to the $Y$ block. As a result, all the groups share one copy of the tile in the cache, while the routed slice of a group, of $p\times\hat{d}\times C$ bytes, e.g., 128\,KiB, stays in the L2 cache.

\mypara{\texorpdfstring{\protect\circnum{4}}{(4)} Fused Slices} For each group, the thread walks through the tile one slice of $\hat{d}$ rows at a time and calls ${\sf FusedSlice}$, which works in three steps. First, for every row and column of the slice, it loads the bytes of all $n$ experts into registers and selects the bytes for the $p$ rows of $A$ with ${\sf Route}$ (Section~\ref{sec:routing-kernel}), which produces the routed slice. Second, it converts the routed FP8 bytes into BF16 with lookup tables held in registers, as KTransformers~\cite{chen2025ktransformers} does. Third, it multiplies them with the same rows of $A$ by \textsc{VDPBF16PS}, whose 16 lanes each serve one row of $A$ and consume two adjacent rows of the weights, and it keeps the products in registers until the end of the slice. Only then does ${\sf FusedSlice}$ add them to ${\it acc}$, so it reads and writes ${\it acc}$ once for each slice. The routed slice is consumed right after ${\sf Route}$ produces it and never leaves the cache, which is the step that Unfused misses. A larger $\hat{d}$ keeps the products in registers for longer, but it also enlarges the routed slice, so the L2 cache bounds $\hat{d}$ as well. Appendix~\ref{app:fusion-details} lists ${\sf FusedSlice}$ and the dequantization of every format.

Putting the four loops together, a thread reads every tile of the experts from DRAM once, and routes and consumes it slice by slice in the cache, so that only the $Y$ block may spill to DRAM. Compared with Unfused, O-MoE thus never writes the $mk$ routed experts to DRAM or reads them back. Next, we show that the four loops also keep the routing hidden.

\mypara{Obliviousness} We observe that KTransformers~\cite{chen2025ktransformers} assigns tasks to activated experts with routing-dependent numbers of tokens. As a critical first step, Algorithm~\ref{alg:projection} partitions output columns across all $n$ experts into fixed tasks of $C$ columns instead. Along with the other step sizes, this partition is independent of routing, and Table~\ref{tab:fusion-params} in Appendix~\ref{app:deployment} lists their settings in our experiments. Routing indices enter only inside registers through ${\sf Route}$ for both weights and quantization scales (Line~\ref{alg:proj-scale-route}, detailed in Appendix~\ref{app:fused-slice}). Lemma~\ref{lem:projection-oblivious} states this guarantee, with its proof in Appendix~\ref{app:proof-projection}.

\begin{lemma}[Obliviousness of Algorithm~\ref{alg:projection}]\label{lem:projection-oblivious}
Under Assumption~\ref{asm:adversary}, any two routing indices of $m$ tokens induce identically distributed memory-address and control-flow traces in ${\sf FusedProjection}$.
\end{lemma}

\section{Decoding: Adapted Square-Root ORAM}\label{sec:oram}

\begin{algorithm}[t]
\caption{${\sf OramMoE}(t,\alpha_t,\mathcal{R}_t,g_t)$}
\label{alg:oram-moe}
\begin{algorithmic}[1]
\Input Step $t$, token $\alpha_t$, indices $\mathcal{R}_t$ of $k$ distinct experts, and gating values $g_t$; reshuffle every $P$ steps.
\Output $o_t=\sum_{j\in[k]} g_{t,j}\cdot{\sf FFN}(\alpha_t,W_{r(t,j)})$.
\PersistentState $n$ expert blocks and $D$ dummy blocks in $n+D$ slots $X$; persistent ${\it pos}$, $\mathcal{L}$, $u$, and ${\it cand}$.
\If{$t \bmod P = 0$}\label{alg:oram-shuffle-begin}
    \State Draw secret $\sigma$ on $[n+D]$ by oblivious Fisher--Yates
    \State $X\gets X'$ by Equation~(\ref{eq:oram-route})
    \State ${\it pos}[i]\gets\sigma^{-1}({\it pos}[i])$ for all $i\in[n+D]$
    \State $\mathcal{L} \gets ()$, $u \gets 0$, ${\it cand}[i] \gets \bot$ for every $i\in[n]$\label{alg:oram-shuffle-end}
\EndIf
\For{$j \gets 0$ \textbf{to} $k-1$}\label{alg:oram-read-begin}
    \Statex \hspace{\algorithmicindent}\parbox[t]{\dimexpr\linewidth-\algorithmicindent\relax}{\raggedright\itshape\hangindent=1em\hangafter=1\strut\makebox[1em][l]{//}Branch-free select with identical accesses.\strut}
    \If{${\it cand}[r(t,j)] = \bot$}
        \State $s \gets$ ${\it pos}[r(t,j)]$, ${\it cand}[r(t,j)] \gets |\mathcal{L}|$
    \Else
        \State $s \gets$ ${\it pos}[n+u]$, $u \gets u+1$
    \EndIf
    \State $c_j \gets {\it cand}[r(t,j)]$, $\mathcal{L} \gets \mathcal{L}\,\|\,(s)$\label{alg:oram-read-end}
\EndFor
\State $\beta_c \gets \sum_{j\in[k]} \mathbf{1}[c_j=c]\cdot g_{t,j}$ for every $c\in[|\mathcal{L}|]$\label{alg:oram-weight}
\State $o_t \gets \sum_{c\in[|\mathcal{L}|]} \beta_c\cdot{\sf FFN}(\alpha_t,X_{\mathcal{L}_c})$\label{alg:oram-kt}
\end{algorithmic}
\end{algorithm}

Recall that the decoding phase only processes $m=1$ token activating $k$ experts. The arithmetic of one token is small, and the runtime is dominated by DRAM traffic. Reusing the fused routing in Section~\ref{sec:fusing} still reads all $n$ experts, whereas the token only needs its $k$ selected experts. Thus, its DRAM traffic is $n/k$ times that of the non-oblivious implementation, which is $32\sim128\times$ for the models in Table~\ref{tab:models}. Such sparse accesses naturally fit ORAM, and one can directly plug in the state-of-the-art SONIC ORAM~\cite{talur2026sonic}. However, since a layer only has hundreds of experts, the constant costs of SONIC outweigh its asymptotic advantage (Section~\ref{sec:eval-single-decode}). Therefore, we turn to the square-root ORAM~\cite{goldreich1996oram}, which is concretely efficient at a small number of blocks.

To hide the experts of a step while reading fewer than $n$ blocks, the square-root ORAM stores the blocks in secret random slots. Each access scans a stash of the items accessed since the last reshuffle, and then reads either the slot of the item or, if the stash already holds it, a dummy slot. Every slot is thus read at most once, and the reads look random to the host. After a period of accesses, all the items are reshuffled into new slots. We keep this access pattern and adapt its two components, the reshuffle and the stash, to the expert blocks of MoE layers, and Section~\ref{sec:eval-oram-ablation} measures the gain of each change.

\label{sec:oram-design}

\mypara{Oblivious Shuffling with {\sf Route}}
We start with the reshuffle. As shown in Algorithm~\ref{alg:oram-moe}, we keep the $n$ expert blocks of a layer and $D$ dummy blocks in $n+D$ secret random slots, where each dummy block has the format of an expert. A secret map ${\it pos}$ records the slot ${\it pos}[i]$ of each block $i$.
Every $P$ steps, O-MoE obliviously reshuffles all $n+D$ blocks of a layer. Since the slots accessed later depend on future routing indices, this reshuffle cannot be fused with the {\sf FFN} and needs to write all the shuffled blocks to DRAM, which requires extreme reshuffle throughput given the massive expert weights. Specifically, each expert block of the models in Figure~\ref{fig:moe-blocks} already takes 4.9\,MB to 126\,MB, and every layer reshuffles hundreds of them together with the $D$ dummy blocks. To achieve an efficient reshuffle, we observe that the reshuffle is itself a routing problem whose indices form a permutation. Thus, O-MoE generates a uniformly random permutation $\sigma$ of length $n+D$ and invokes {\sf Route} at every byte position $f$:%
\begin{equation} \label{eq:oram-route}
\begin{aligned}
&\big(X'_0[f],\dots,X'_{n+D-1}[f]\big)\\
&\quad={\sf Route}((X_0[f],\dots,X_{n+D-1}[f]),\sigma),\; f\in[b],
\end{aligned}
\end{equation}
where $X_s$ and $X'_s$ are the blocks in slot $s$ before and after the reshuffle, which is oblivious by Lemma~\ref{lem:route-oblivious}. As $\sigma$ and ${\it pos}$ only hold $n+D$ indices rather than large expert blocks, we draw $\sigma$ by a Fisher--Yates shuffle~\cite{durstenfeld1964algorithm} and update ${\it pos}$, both with linear scans.%

\begin{figure}[t]
\centering
\includegraphics[width=0.62\textwidth]{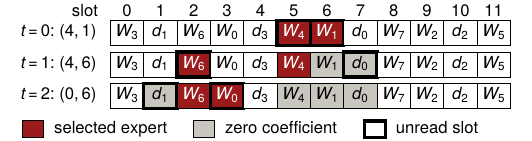}
\caption{The $P$ steps between two reshuffles in Algorithm~\ref{alg:oram-moe} with $n=8$, $k=2$, $D=4$, and $P=3$. Each row is a step with its selected experts, and each box is a slot labeled with its block. At $t=1$, the reused expert 4 is computed from its earlier slot, and the dummy $d_0$ is read in its place.}
\label{fig:oram-example}
\end{figure}

\mypara{Stash-Free Access} With the blocks reshuffled, we turn to the stash. Instead of copying accessed blocks into a stash, O-MoE leaves all blocks in their shuffled slots and re-reads every slot touched since the last reshuffle (Figure~\ref{fig:oram-example}). Specifically, the first step after a reshuffle accesses $k$ shuffled slots, and  the second step touches $k$ unread slots (with dummies for reused experts, such as $d_0$ at $t=1$) and the $k$ previous slots, i.e., $2k$ slots in total. As later steps read $3k, 4k, \dots$ slots until the next reshuffle, the slots read so far naturally serve as an {\it in-place stash} in DRAM, and O-MoE trades extra {\sf FFN}s to avoid copying large blocks into a stash. This yields the exact output, since the experts are read-only and the aggregation is a weighted sum that neither requires contiguous inputs nor depends on evaluation order:%
\begin{equation*}
o_t=\sum_{c\in[|\mathcal{L}|]}\beta_c\cdot{\sf FFN}(\alpha_t,X_{\mathcal{L}_c})=\sum_{j\in[k]}g_{t,j}\cdot{\sf FFN}(\alpha_t,W_{r(t,j)}),
\end{equation*}
where every dummy or unselected slot receives $\beta_c=0$ and drops out regardless of slot order. All lookups, updates, and branches on ${\it pos}$, ${\it cand}$, and $\beta$ use linear scans or register lookups, and both cases of a branch make the same accesses.%

\mypara{Efficiency}\label{sec:oram-cost}
To compare with the routing for prefilling, we count the expert blocks that Algorithm~\ref{alg:oram-moe} transfers between DRAM and the CPU and the {\sf FFN}s computed in each step. First, the reshuffle reads and writes all the $n+D$ slots once every $P$ steps. Second, step $t$ reads $k\cdot((t \bmod P)+1)$ slots and computes the {\sf FFN} on each of them (Line~\ref{alg:oram-kt}). Since each step after the first may reuse all its $k$ experts, we set $D$ to at least $k(P-1)$ so that the dummy blocks do not run out. By averaging over $P$ steps, a step transfers
\begin{equation*}
{\sf Comm}=\frac{2(n+D)}{P}+\frac{k(P+1)}{2}\approx\frac{2n}{P}+\frac{kP}{2}+O(k)
\end{equation*}
blocks and computes $k(P+1)/2$ {\sf FFN}s. Choosing $P=\Theta(\sqrt{n/k})$ leads to $O(\sqrt{kn})$ block transfers and $O(\sqrt{kn})$ {\sf FFN}s in each step. In contrast, the fused routing in Section~\ref{sec:fusing} reads all $n$ experts to compute $k$ {\sf FFN}s. For example, DeepSeek-V4-Flash has $n=256$ and $k=6$, and with $P=11$ and $D=64$ in our evaluation, a step transfers about 94 blocks rather than 256, while computing 36 {\sf FFN}s rather than 6. Since single-token decoding is bound by DRAM traffic, O-MoE trades these extra {\sf FFN}s for fewer expert reads.

\mypara{Obliviousness} Finally, we show that this design hides the routing. As shown in Figure~\ref{fig:oram-example}, the host can observe that each step re-reads the slots of the previous steps and reads $k$ new random ones. Every reshuffle has a fixed trace, as it draws $\sigma$ with linear scans and moves the blocks with {\sf Route}. Within a period, the $k$ new slots of each step are drawn uniformly without replacement from the unread slots, whether they hold the selected experts or dummies, and the dummies never run out by the choice of $D$. We state this guarantee below, with its proof in Appendix~\ref{app:proof-oram}.

\begin{lemma}[Obliviousness of Algorithm~\ref{alg:oram-moe}]
\label{lem:oram-oblivious}
Under Assumption~\ref{asm:adversary}, any two routing sequences of the same length induce identically distributed memory-address and control-flow traces in Algorithm~\ref{alg:oram-moe}.
\end{lemma}

\section{O-MoE Framework}\label{sec:implementation}

\subsection{MoE Layer Inference}

\begin{algorithm}[t]
\caption{${\sf O\text{-}MoE}(W,\alpha,\mathcal{R},g)$}
\label{alg:omoe}
\begin{algorithmic}[1]
\Input Inputs of Interface~\ref{intf:moe}.
\Output MoE outputs $o_0,\dots,o_{m-1}$.
\PersistentState ORAM state of the layer and counter $\tau$, $0$ at entry.
\If{$m>1$}
    \State $A_{tk+j}\gets\alpha_t$ for all $t\in[m]$, $j\in[k]$
    \State $Y^{\rm gate}\gets{\sf FusedProjection}(W^{\rm gate},A,\mathcal{R})$
    \State $Y^{\rm up}\gets{\sf FusedProjection}(W^{\rm up},A,\mathcal{R})$
    \State $A\gets\psi(Y^{\rm gate})\odot Y^{\rm up}$
    \State $Y^{\rm down}\gets{\sf FusedProjection}(W^{\rm down},A,\mathcal{R})$
    \State $o_t\gets\sum_{j\in[k]}g_{t,j}\cdot Y^{\rm down}_{tk+j}$ for all $t\in[m]$
\Else
    \State $o_0\gets{\sf OramMoE}(\tau,\alpha_0,\mathcal{R}_0,g_0)$
    \State $\tau\gets\tau+1$
\EndIf
\end{algorithmic}
\end{algorithm}

To serve both stages, Algorithm~\ref{alg:omoe} implements Interface~\ref{intf:moe} by dispatching on the number of tokens $m$. It uses the fused projection in Section~\ref{sec:fusing} for prefilling ($m>1$), and switches to ${\sf OramMoE}$ in Section~\ref{sec:oram} for single-token decoding ($m=1$). Combining Lemmas~\ref{lem:route-oblivious}, \ref{lem:projection-oblivious}, and~\ref{lem:oram-oblivious} with fixed-address, fixed-control-flow activation and aggregation gives the following result, with its proof in Appendix~\ref{app:proof-omoe}.

\begin{theorem}[Routing Obliviousness of O-MoE]
\label{thm:omoe-oblivious}
Under Assumption~\ref{asm:adversary}, Algorithm~\ref{alg:omoe} satisfies Definition~\ref{def:routing-obliviousness}.
\end{theorem}

\mypara{Switching between the Two Paths}
We note that the fused routing path and the ORAM need different expert layouts. If DRAM is large enough for both layouts, O-MoE keeps a copy for each path. Otherwise, decoding merges the layout conversion into its first oblivious shuffle, which routes all the experts once within seconds, and after the last decoding step, O-MoE restores the layout in the same way, off the critical path of the request (Appendix~\ref{app:deployment}).

\subsection{Integration into SGLang}\label{sec:impl-integration}

We integrate O-MoE into SGLang~\cite{zheng2024sglang} as a drop-in KTransformers CPU backend~\cite{chen2025ktransformers}, enabled with a single configuration option while leaving the GPU runtime and serving pipeline unchanged. At model loading, O-MoE packs each layer's expert weights into the byte-major layout of Section~\ref{sec:routing-kernel}. During inference, each MoE layer transfers token activations, routing indices, and gating values between the GPU and CPU through pinned memory buffers. We also verify that, on one layer of every model, O-MoE matches KT up to rounding, i.e., a relative $\ell_1$ error below $10^{-3}$. End to end, this rounding barely changes the accuracy. In the standard perplexity test~\cite{shazeer2017outrageously}, which measures how well a model predicts a text (lower is better), DeepSeek-V4-Flash reaches 2.735 with O-MoE and 2.744 with KT on 32K tokens of Wikipedia.%

To connect Theorem~\ref{thm:omoe-oblivious} with our compiled implementation, we also record every executed instruction and memory address of one MoE layer of DeepSeek-V4-Flash with DynamoRIO~\cite{bruening2003dynamorio} under 11 inputs. The traces of O-MoE are identical in prefilling, and in decoding they only differ in the random slots, whose distribution stays the same (Appendix~\ref{app:trace}). By contrast, the traces of KT differ under every pair of distinct routings.

\section{Experiments} \label{sec:eval}

\subsection{Experimental Setup}\label{sec:eval-setup}
\mypara{Platform} All the experiments are conducted inside TEEs on a server with an AMD EPYC 9534 processor and an NVIDIA H100 GPU. On the CPU, we run an SEV-SNP confidential VM with 120 vCPUs and 450\,GiB of memory.
The GPU is attached to this VM in confidential computing mode, and both TEEs pass remote attestation. Thus, every reported time includes memory and transfer encryption.\footnote{This Zen~4 processor predates the ciphertext hiding in Section~\ref{sec:threat-model}, and thus it only serves to measure the performance.}

\mypara{Models} Our prefilling and decoding experiments cover the six open-weight MoE models in Table~\ref{tab:models}, with 128, 256, or 512 routed experts in each layer. For brevity, we abbreviate DeepSeek-V4 as DS4, Llama-4 as Llama4, DS4-Flash-Base as DS4-Base, and Qwen3.5-122B-A10B as Qwen3.5-122B. We use the released expert weights without changing their quantization, with a community GGUF release for Llama4-Maverick. Appendix~\ref{app:deployment} gives the parameters of Algorithms~\ref{alg:projection} and~\ref{alg:oram-moe} and the other deployment details.

\begin{table}[t]
\centering
\caption{Models used in the evaluation, where Layers counts the MoE layers, and each token selects $k$ of the $n$ routed experts in each layer.}
\label{tab:models}
\footnotesize
\setlength{\tabcolsep}{4.5pt}
\begin{tabular}{lccccc}
\toprule
Model & Params & Precision & Layers & $n$ & $k$ \\
\midrule
DeepSeek-V4-Flash & 284B & MXFP4 & 43 & 256 & 6 \\
DeepSeek-V4-Flash-Base & 284B & FP8 & 43 & 256 & 6 \\
Qwen3-Next-80B & 80B & FP8 & 48 & 512 & 10 \\
Qwen3.5-122B-A10B & 122B & BF16 & 48 & 256 & 8 \\
Llama-4-Maverick & 400B & Q4\_K/Q5\_K & 24 & 128 & 1 \\
MiniMax-M2.1 & 230B & FP8 & 62 & 256 & 8 \\
\bottomrule
\end{tabular}
\end{table}

\mypara{Baselines} We list the evaluated baselines below, which all use the same 96 threads unless noted otherwise.
\begin{itemize}[leftmargin=*]
  \item \emph{KT}: the original KTransformers~\cite{chen2025ktransformers}, which serves as the CPU backend for MoE models in SGLang~\cite{zheng2024sglang}. It starts one task for each selected expert, and this task gathers only the tokens routed to the expert, so its memory accesses follow the routing.
  \item \emph{Scan-All} (Section~\ref{sec:routing-alternatives}): the dense baseline of cryptographic MoE inference~\cite{zhou2025cryptomoe,shen2026secmoe}, built on KTransformers with every expert gathering all tokens and zero gating values for the unselected experts, which gives the same outputs as KT up to floating-point rounding.
  \item \emph{Oblivious Expansion} (Section~\ref{sec:routing-alternatives}): the oblivious expansion~\cite{mavrogiannakis2025obliviator,sasy2025teems}, which we run with the code of ORCompact~\cite{sasy2022compaction} and TEEMS~\cite{sasy2025teems}\footnote{\url{https://crysp.uwaterloo.ca/software/obliv/} and \url{https://git-crysp.uwaterloo.ca/iang/teems}} before the native {\sf FFN}s.
  \item \emph{Unfused} (Section~\ref{sec:fusing-observation}): {\sf Route} without fusion, which materializes $B$ in DRAM before the native {\sf FFN}s.
  \item \emph{SONIC}~\cite{talur2026sonic} (Section~\ref{sec:challenges}): the state-of-the-art ORAM for hardware enclaves. We time its public artifact\footnote{\url{https://zenodo.org/records/21522021}} on one layer during decoding, with the number of threads at which it runs fastest (Appendix~\ref{app:eval-settings}).
\end{itemize}

\subsection{End-to-End Performance}\label{sec:eval-prefill}

To evaluate the end-to-end performance of O-MoE, we time all the layers on both the GPU and the CPU. In prefilling, a forward pass processes all the $m$ input tokens of a prompt, and its time is the time to first token (TTFT). In decoding, every forward pass generates one output token, and we report the amortized time per output token (TPOT). To compare across models, we normalize the TTFT and TPOT of each system to those of KT on the same model and input, so that a normalized value of $x$ means $x$ times the time of KT.

\begin{figure*}[t]
\centering
\includegraphics[width=\textwidth]{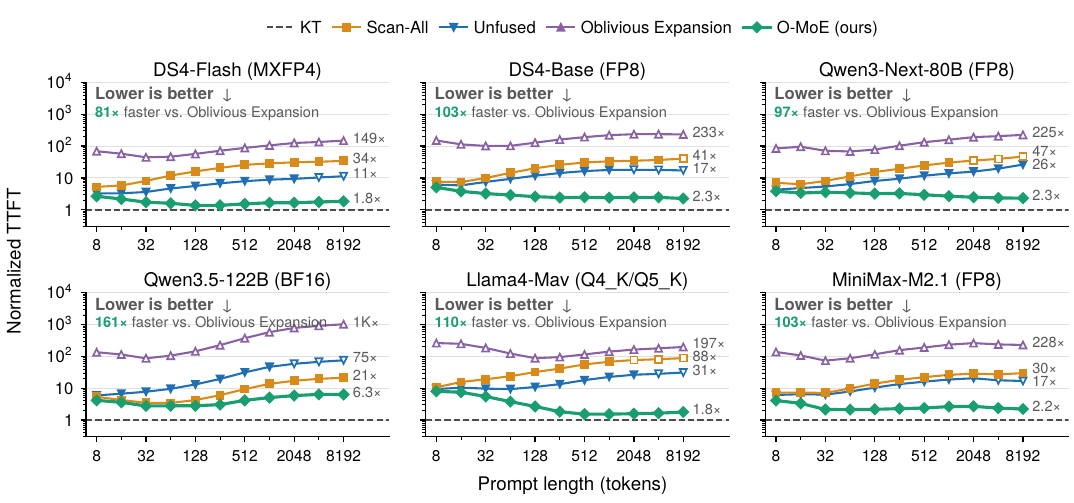}
\caption{Time to first token (TTFT) for prefilling one prompt of 8 to 8192 tokens in the TEE, normalized to KT, with prompts from Wikipedia articles (Appendix~\ref{app:eval-settings}).  Solid markers time one forward pass after warming up the server to rule out the startup latency. Hollow markers are single-layer estimates. When an end-to-end run is feasible, the single-layer estimate is within $4.5\%$ of the measured time in 44 of 45 cases. For the largest prompts, we also extrapolate the layer time (Appendix~\ref{app:eval-settings}).}%
\label{fig:eval-prefill}
\end{figure*}

\mypara{Prefilling} Figure~\ref{fig:eval-prefill} reports the normalized TTFT for one prompt of 8 to 8192 tokens.
Since some end-to-end runs of Scan-All are prohibitively long, and Unfused and Oblivious Expansion keep the routed experts next to the model, we estimate them from one MoE layer (Appendix~\ref{app:eval-settings}).%

First, we observe that O-MoE scales with the prompt length, since all the tokens of a prompt share one scan of the weights of all experts. On the five models with quantized experts, its normalized TTFT falls to about $2\times$ at 8192 tokens. For example, on DS4-Flash, KT and O-MoE take 39.3 and 72.4 seconds, whereas Scan-All takes 1348 seconds. The exception is the BF16 model, whose normalized TTFT rises for long prompts, since routing its \mbox{2-byte} weights takes more instructions for every multiply-add (Section~\ref{sec:eval-breakdown}).
Second, the baselines fall behind O-MoE on long prompts. From 8 to 8192 tokens, the normalized TTFT of Scan-All rises from $5.2\sim11\times$ to $21\sim88\times$, since it evaluates all $n$ experts for each token rather than the $k$ selected ones. At 8192 tokens, Unfused and Oblivious Expansion reach $11\sim75\times$ and $149\sim1018\times$, as both write the $mk$ routed experts to DRAM, and thus O-MoE prefills $81\sim161\times$ faster than Oblivious Expansion.

\begin{figure}[t]
\centering
\includegraphics[width=0.62\textwidth]{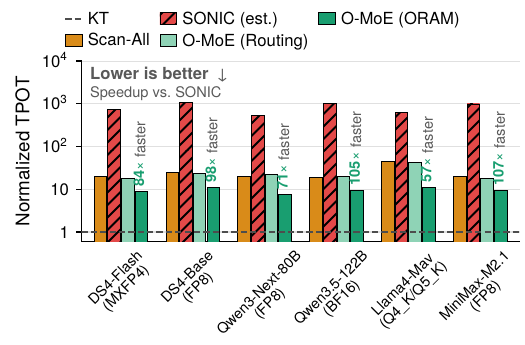}
\caption{Amortized time per output token (TPOT) of single-token decoding ($m=1$) with 128-token prompts, normalized to KT and measured end to end in the TEE. Labels give the speedup of O-MoE (ORAM) over SONIC, which is estimated in its favor.}
\label{fig:eval-single-decode}
\end{figure}

\mypara{Decoding}\label{sec:eval-single-decode} Now, we evaluate decoding with a single sequence, where every MoE layer receives one token in each step, and thus O-MoE switches to the square-root ORAM of Section~\ref{sec:oram}. Since the cost of a step varies between two reshuffles, we report the amortized TPOT over $4P$ steps with four reshuffles. As shown in Figure~\ref{fig:eval-single-decode}, we measure decoding after a 128-token prompt and include O-MoE (Routing), which scans all experts in every step. We note that SONIC is estimated from one layer in its favor, with its fastest configuration, all the block accesses of a layer at once, and no cost for copying the fetched experts (Appendix~\ref{app:eval-settings}).%

First, the ORAM substantially reduces the decoding cost. O-MoE (ORAM) cuts the TPOT of O-MoE (Routing) by $2.0\sim3.8\times$, and its normalized TPOT drops from $18\sim43\times$ to $7.7\sim11\times$, which is also $1.9\sim4.0\times$ lower than that of Scan-All. This is because O-MoE (Routing) still reads all $n$ experts for one token. In contrast, the ORAM reads only $k$ fresh slots and re-reads the slots of the period in each step, and its advantage grows with the sparsity $n/k$. For example, the largest reduction appears on Llama4-Maverick, which selects one of 128 experts.
Second, a general ORAM is far from practical for MoE decoding. Even with a favorable estimate, SONIC spends 16 to 75 seconds on every output token, and thus O-MoE (ORAM) is $57\sim107\times$ faster. The reason is that SONIC targets asymptotic efficiency and pays large constant costs on every access, whereas a layer only has hundreds of experts.
Third, oblivious decoding remains costly. Although O-MoE keeps the normalized TPOT at about $10\times$, its {amortized TPOT is still 0.22 to 0.75 seconds}, and every $P$-th step reshuffles all the layers in 1.6 to 5.3 seconds (Appendix~\ref{app:deployment}).

\subsection{Performance Breakdown for Routing}\label{sec:eval-breakdown}
To explain the performance of O-MoE, we focus on the CPU side and measure the time of a single MoE layer. Specifically, we take the middle MoE layer of the three models in Table~\ref{tab:breakdown}, feed it the routing that the model produces for the prompts of Figure~\ref{fig:eval-prefill}, and run it with the same 96 threads in the TEE. Since the confidential VM does not expose the hardware counters, we count its cycles and memory accesses with the same binary on the host, which runs the layer within 6\% of the TEE time.

\begin{table*}[t]
\centering
\caption{Time breakdown of one MoE layer with 8192 tokens. $T$ is measured in the TEE and the rest on the host with the same binary. In each row, Idle, Core, and Memory stall sum to 100\% up to rounding, and Appendix~\ref{app:eval-settings} describes each column.}
\label{tab:breakdown}
\footnotesize
\setlength{\tabcolsep}{3pt}%
\begin{tabular}{llr@{\hspace{10pt}}rrrrrrr@{\hspace{10pt}}rrr}
\toprule
\multirow{2}{*}[-0.2\normalbaselineskip]{Model} & \multirow{2}{*}[-0.2\normalbaselineskip]{System} & \multirow{2}{*}[-0.2\normalbaselineskip]{$T$ (ms)} & \multirow{2}{*}[-0.2\normalbaselineskip]{Idle (\%)} & \multicolumn{2}{c}{Core (\%)} & \multicolumn{4}{c}{Memory stall (\%)} & \multicolumn{3}{c}{DRAM reads (GB)} \\
\cmidrule(lr){5-6} \cmidrule(lr){7-10} \cmidrule(lr){11-13}
 & & & & Issue & Stall & Experts & $Y$ & Other & Cache & Experts & $Y$ & Total \\
\midrule
\multirow{2}{*}{DS4-Flash (MXFP4)} & KT & 747 & 12.2 & 26.4 & 56.0 & 0.0 & 0.1 & 3.5 & 1.7 & 3.70 & 1.0 & 13.9 \\
 & O-MoE & 1333 & 10.2 & 16.5 & 42.2 & 0.2 & 5.0 & 0.9 & 25.0 & 3.42 & 59.3 & 69.7 \\
\midrule
\multirow{2}{*}{DS4-Base (FP8)} & KT & 758 & 10.0 & 25.3 & 59.2 & 0.1 & 0.0 & 4.4 & 0.9 & 5.92 & 0.1 & 19.1 \\
 & O-MoE & 1839 & 7.7 & 17.6 & 42.0 & 0.5 & 3.4 & 0.7 & 28.3 & 6.45 & 66.5 & 84.4 \\
\midrule
\multirow{2}{*}{Qwen3.5-122B (BF16)} & KT & 247 & 53.0 & 11.3 & 26.5 & 0.2 & 0.2 & 7.0 & 1.3 & 4.49 & 0.8 & 12.9 \\
 & O-MoE & 1364 & 12.5 & 13.7 & 30.8 & 0.9 & 1.9 & 4.6 & 36.1 & 4.83 & 43.0 & 103.7 \\
\bottomrule
\end{tabular}
\end{table*}

\mypara{Time Breakdown} As shown in Table~\ref{tab:breakdown}, we split the time of one layer with 8192 tokens into the idle time at barriers, the time in the cores, and the stalls on memory. We measure the shares of the cores with the top-down counters~\cite{yasin2014topdown}, and attribute the memory stalls to the buffers of the layer by sampling its loads with AMD IBS~\cite{drongowski2007ibs} (Appendix~\ref{app:eval-settings}). We observe that DRAM is not the bottleneck of O-MoE, although it reads all $n$ experts. On the one hand, the loads of the experts only stall for 0.2\% to 0.9\% of the time, since the hardware prefetchers fetch the sequentially scanned weights in advance. On the other hand, the $Y$ blocks are evicted to DRAM between tiles, and bring 43 to 67\,GB of reads, far more than the experts. This traffic is still an order of magnitude smaller than writing the $mk$ routed experts back to DRAM, and it overlaps with the computation, taking 1.9\% to 5.0\% of the time. As a result, DRAM stalls account for only 5\% to 9\% of the additional time of O-MoE, whereas 83\% to 90\% stays in the cores and caches.

\begin{figure}[t]
\centering
\includegraphics[width=0.62\textwidth]{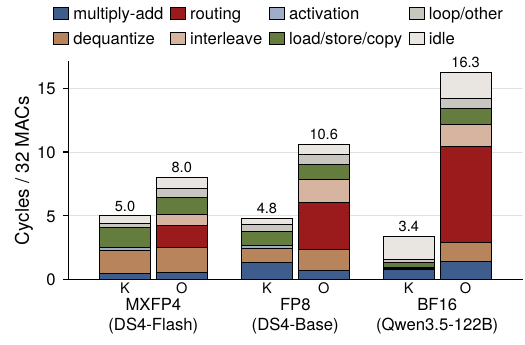}
\caption{Cycles of one MoE layer with $m=8192$ tokens for every 32 multiply-adds (MACs), for KT (K) and O-MoE (O).}
\label{fig:breakdown-instr}
\end{figure}

\mypara{Cycle Breakdown} To understand the time inside the cores, we break down the cycles of one layer with 8192 tokens in Figure~\ref{fig:breakdown-instr}. We observe that O-MoE takes $1.6\times$, $2.2\times$, and $4.8\times$ the cycles of KT on weights of 0.5, 1, and 2 bytes, respectively. Most of the additional cycles come from routing and interleaving, which pairs the values of two adjacent rows for \textsc{VDPBF16PS}, and the share of routing grows from 21\% to 47\% with the bytes of each weight. This is because {\sf Route} processes every byte of the $n$ experts, while the number of multiply-adds stays the same.

\mypara{Runtime Breakdown Analysis} We now explain the slowdown of O-MoE for long prompts. We note that the slowdown of a single layer in Table~\ref{tab:breakdown} is close to the end-to-end slowdown in Figure~\ref{fig:eval-prefill}, i.e., $1.8\times$, $2.4\times$, and $5.5\times$ against $1.8\times$, $2.3\times$, and $6.3\times$ on MXFP4, FP8, and BF16. This is because the GPU computes the attention and dense layers much faster than the CPU computes the experts, which thus dominate the end-to-end time. Moreover, since the time of a layer mostly stays inside the cores and the caches, which the CPU cycles fully count, the slowdown closely follows the ratio of the cycles in Figure~\ref{fig:breakdown-instr}, i.e., $1.6\times$, $2.2\times$, and $4.8\times$ on the three formats. Overall, the cost of obliviousness mainly lies in the CPU cycles of routing every expert byte.

\subsection{Ablation of the ORAM Design}\label{sec:eval-oram-ablation}
To understand the gain of each change that O-MoE makes to the square-root ORAM in Section~\ref{sec:oram}, we replace them one at a time with their counterparts in the standard construction. This gives four variants: (1)~O-MoE itself, (2)~\emph{stash access}, which collects the $k$ blocks of every step into a stash and scans it in each later step of the period, (3)~\emph{WaksShuffle}, which reshuffles the slots by the Waksman network of WaksShuffle~\cite{sasy2023wakson} instead of the routing kernel, and (4)~\emph{WaksShuffle + stash}, which replaces both and gives the standard square-root ORAM. We run all four variants on one MoE layer of DS4-Flash with one token in each step and the same routing from the prompts of Figure~\ref{fig:eval-prefill}. As each change shifts the balance of the reshuffle and the access, every variant uses its best $P$ and $D$ (Appendix~\ref{app:eval-settings}).%

\begin{figure}[t]
\centering
\includegraphics[width=0.62\textwidth]{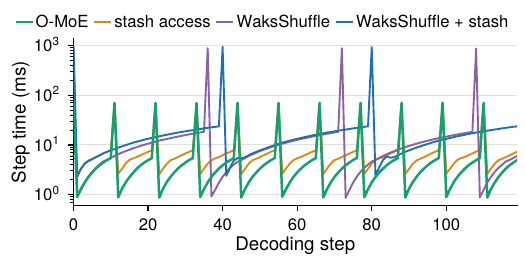}
\caption{Time of every decoding step in one MoE layer of DS4-Flash, as the median over five runs, where every variant uses its best $P$ and $D$.}
\label{fig:oram-ablation}
\end{figure}

As shown in Figure~\ref{fig:oram-ablation}, the main gain of O-MoE comes from its reshuffle. Specifically, the peaks of O-MoE are its reshuffle steps of 70\,ms, and its other steps take at most 5.5\,ms. By contrast, a reshuffle with WaksShuffle takes 0.88 to 0.94 seconds, since its oblivious swaps move every block of megabytes many times. Therefore, variants (3) and (4) have to amortize the reshuffle over a longer period, which also enlarges their slots and stash to 1.82 and 2.85 times the memory of the experts. Even at their best settings, their amortized step times are 33.8 and 36.5\,ms, which are $3.7\times$ and $4.0\times$ the 9.16\,ms of O-MoE. Moreover, with the same reshuffle, variant (2) takes 11.45\,ms, $1.25\times$ that of O-MoE.

\section{Related Work}
We further discuss confidential inference of LLMs and MoE models beyond TEEs. Cryptographic inference based on MPC and FHE~\cite{kei2025shaft,zheng2024permllm,ugurbil2025fission,gao2026euston,li2025privatetransformersurvey} provides a provable guarantee without trusted hardware, and CryptoMoE~\cite{zhou2025cryptomoe} and SecMoE~\cite{shen2026secmoe} extend it to MoE models by balancing expert loads or selecting experts under homomorphic encryption, respectively. However, these protocols are much slower than non-private inference, and take seconds to tens of seconds for a single token even with only about 7B parameters~\cite{cryptoeprint:2026/1544}. Differential privacy offers another defense at near-plaintext speed by perturbing the embeddings in the forward pass~\cite{du2023dpforward}, but trades accuracy for a probabilistic guarantee.
By contrast, confidential inference on trusted hardware runs at near-plaintext speed with exact outputs, e.g., a confidential H100 GPU only adds 4\% to 8\% to the inference of Llama-2 models~\cite{zhu2024hopperbench}. However, the whole model must fit in the memory of the confidential accelerator, and the access patterns outside the accelerator (e.g., in CPU DRAM) are left out of scope by the schemes in the recent survey~\cite{cryptoeprint:2026/1544}. Closest to our setting, OTRO~\cite{lee2026otro} adapts the square-root ORAM to the lightweight tokenizer at the entry of confidential inference, and thus complements O-MoE. Unlike these works, O-MoE hides expert routing in CPU memory, with far less overhead than cryptographic inference.

\section{Conclusion}
In this paper, we present O-MoE, a framework that enables efficient and oblivious MoE model inference in CPU--GPU hybrid confidential computing, which fuses oblivious routing into the {\sf FFN} computation for prefilling and adapts the square-root ORAM for decoding. Our future work includes concurrent serving in TEEs, with request scheduling, multi-tenant isolation, and KV cache management. We also plan to cover the other hybrid approach that fetches the activated experts to the GPU~\cite{xue2024moe,cao2025moe}.%

\printbibliography

\appendices

\section{Details of the Page-Fault Attack}\label{app:side-attack}

\mypara{Setup}  To show that the first arrow of Equation~(\ref{eq:leakage-chain}) still holds in a real CVM, we run one MoE layer of MiniMax-M2.1 with the original FP8 kernel of KTransformers~\cite{chen2025ktransformers} in a fresh SEV-SNP guest without transparent huge pages, and with one worker thread, as the SEV-Step setup on our platform only boots guests with one vCPU. The layer prefills 256 tokens with the routing indices of a real prompt and constant weights, since the addresses of the gather only depend on these indices. The host tracks page faults with SEV-Step~\cite{wilke2024sevstep} and finds the gather buffer from the pages written in a profiling pass, while the guest reports the address of the activation buffer and the set of activated experts, both following from the exact addresses in Assumption~\ref{asm:adversary}, and dumps the routing indices only for scoring.

\mypara{From Page Faults to Routing}  The host revokes the access to the activation buffer and the gather buffer in the nested page tables, so that every read of the former and every write of the latter traps as a page fault with the address of a 4\,KB page. The gather copies the 6\,KB row of $\alpha_t$ into the sub-region of each expert of token $t$, where the sub-regions follow the order of the experts and list their tokens in increasing order. Since a row spans two pages, two consecutive read faults determine $t$, and the next write fault gives the row that receives it. Therefore, when sorted by address, the token indices of the write faults increase inside every sub-region and drop between two experts. By splitting the writes at the $A-1$ largest drops for the $A$ activated experts, and labeling the sub-regions with these experts in increasing order, the host learns $\mathcal{R}_t$ of every token $t$.

\mypara{Results} On one layer with the routing of a real prompt, and given the activated experts, we observe that the host recovers all the $mk=2048$ token--expert pairs. Because the MoE layers run sequentially, which gives the host a clear separation between two layers with the same shape and gather, the procedure can be extended to the other layers of a forward pass. Similarly, with more worker threads, which share the tokens of the gather, the host matches the read and write faults of every row and removes duplicates.

\section{Validation of Obliviousness}\label{app:validation}\label{app:constant-time}

\begin{figure}[t]
\centering
\includegraphics[width=0.62\textwidth]{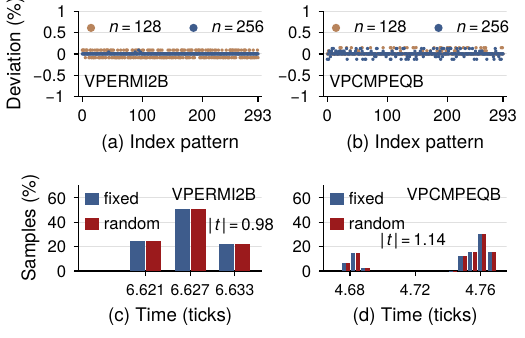}
\caption{Timing of \textsc{VPERMI2B} (left) and \textsc{VPCMPEQB} (right) in the SEV-SNP guest. (a, b) Median time of each index pattern relative to the overall median. (c, d) Share of samples at each timer value with fixed or random indices for $n=256$, where $|t|$ excludes the slowest $5\%$.}
\label{fig:ctime}
\vspace{-6pt}%
\end{figure}

\mypara{Instruction Timing} We first note that \textsc{VPCMPEQB} and \textsc{VPERMI2B} belong to the AVX-512BW and AVX-512 VBMI extensions~\cite{intel-sdm}, which AMD EPYC processors have supported since Zen~4~\cite{amd-zen4-guide} and Intel Xeon processors since Sapphire Rapids, the first generation with TDX~\cite{cheng2024tdxdemystified}. However, AMD documents no data-independent timing for these two instructions. We therefore test them on our platform, since an operand-dependent instruction would run faster or slower under different indices. Following prior timing analyses~\cite{reparaz2017dudect,abel2019uops}, we pin a benchmark to one guest CPU and time 4096 executions of each instruction with \texttt{RDTSCP}, for $n=128$ and $n=256$. First, over 294 patterns of indices, including all the indices on one expert, on half of the experts, and random indices, the median time of every pattern stays within $0.15\%$ of the overall median, about the resolution of the timer (Figure~\ref{fig:ctime}(a, b)). Second, to expose a smaller dependence, we follow dudect~\cite{reparaz2017dudect} with 200{,}000 samples, each randomly using fixed indices on expert 0 or fresh random ones. The two classes place the same share of samples on every timer value (Figure~\ref{fig:ctime}(c, d)), and Welch's $t$-test, i.e., the difference between their mean times divided by its standard error, gives $|t|<2$ in all cases. Therefore, we detect no timing dependence on our platform, though it does not prove constant time on all inputs or CPUs.

\mypara{Access Traces}\label{app:trace} To check Theorem~\ref{thm:omoe-oblivious} on the compiled code, we run one MoE layer of DS4-Flash with one thread under DynamoRIO~\cite{bruening2003dynamorio}, which records every executed instruction and memory access. We use 11 inputs, from real routings to all the tokens on six experts and uniformly random ones, as well as random or zero tokens and gating values, and exclude the waiting loops of the worker pool, which spin until the other tasks finish and thus only reflect their time, covered by Instruction Timing above. As the ORAM reads random slots by design, we number its slots by first access in each period, and test the slots it reads under four routings over 202 periods each. As shown in Table~\ref{tab:trace}, every trace of O-MoE is identical under all the inputs. Moreover, the ORAM reads its 320 slots uniformly (chi-squared $p>0.99$), and for every pair of routings, each of the 66 slots read in a period has the same distribution ($p\ge 0.15$ after the Bonferroni correction for the 66 tests).%

\begin{table}[t]
\centering
\caption{Traces of a DS4-Flash layer across inputs, where Records counts the instructions and accesses of a run, Tasks is the number of tasks in each parallel phase, and $^\ast$ marks slots renumbered by first access.}
\label{tab:trace}
\footnotesize
\setlength{\tabcolsep}{3pt}
\begin{tabular}{@{}lcccccc@{}}
\toprule
\multirow{2}{*}{System} & \multirow{2}{*}{$m$} & \multirow{2}{*}{Inputs} & \multirow{2}{*}{Records} & \multicolumn{3}{c@{}}{Identical} \\
\cmidrule(l{2pt}){5-7}
& & & & Instr. & Addr. & Tasks \\
\midrule
O-MoE (Routing) & 8, 128, 512 & 11 & 1.9--45\,B & $\checkmark$ & $\checkmark$ & $\checkmark$ \\
O-MoE (ORAM) & 1 & 11 & 58.5\,B & $\checkmark$ & $\checkmark^\ast$ & $\checkmark$ \\
\addlinespace[2pt]
\multirow{2}{*}{KT} & 8, 128 & 6 & 0.53--8.4\,B & $\times$ & $\times$ & $\times$ \\
 & 1 & 6 & 0.07\,B & $\checkmark$ & $\times$ & $\checkmark$ \\
\bottomrule
\end{tabular}%
\end{table}

\section{Details of the Fused Projection}\label{app:fusion-details}

\mypara{Fused Slice}\label{app:fused-slice} To complement Section~\ref{sec:fusing-schedule}, we detail the innermost loop of Algorithm~\ref{alg:projection} (\circnum{4}), which Algorithm~\ref{alg:fused-slice} lists for FP8 weights. For a group of $p$ rows of $A$ and a slice of $\hat d$ weight rows, ${\sf FusedSlice}$ updates the accumulators by%
\begin{equation}\label{eq:slice-acc}
{\it acc}[q][c] \mathrel{+}= \sum_{\ell\in[\hat d]} \hat{A}[q][\ell]\cdot \hat{W}_{\bar{r}_q}[\ell][c],\quad q\in[p],\ c\in[C].
\end{equation}
Specifically, Lines~\ref{alg:fuse-route-begin}--\ref{alg:fuse-route-end} route the bytes of all $n$ experts at every row and column of the slice into the routed slice $\tilde W$. Then, for every column and every 64 rows of $A$, the inner loop dequantizes two adjacent rows of routed bytes into BF16 inside registers and multiplies them with $\hat A$ by \textsc{VDPBF16PS}, whose 16 lanes each serve one row of $A$ and consume two adjacent rows of weights. Thus, ${\sf FusedSlice}$ reads and writes ${\it acc}$ once for each slice, and we choose $p$, a multiple of 64, and $\hat d$ such that the routed slice of $p\times\hat d\times C$ bytes stays in the L2 cache. Finally, each task transposes its $Y$ block so that every output row is contiguous in memory.

\begin{algorithm}[t]
\caption{${\sf FusedSlice}(\hat{W}, \hat{A}, \bar{r}, {\it acc})$ for FP8 weights}
\label{alg:fused-slice}
\begin{algorithmic}[1]
\Input Slice $\hat{W}$ of $n\times \hat{d}\times C$ bytes ($\hat{W}_i$ of expert $i$), $p\times \hat{d}$ BF16 entries $\hat{A}$, indices $\bar{r}\in[n]^p$, $p\times C$ accumulators ${\it acc}$.
\Output ${\it acc}$ updated by Equation~(\ref{eq:slice-acc}).
\For{$\ell \gets 0$ \textbf{to} $\hat{d}-1$, $c \gets 0$ \textbf{to} $C-1$}\Comment{route}\label{alg:fuse-route-begin}
    \State $(\tilde{W}[q][\ell][c])_{q\in[p]} \gets {\sf Route}((\hat{W}_i[\ell][c])_{i\in[n]},\bar{r})$\label{alg:fuse-route-end}
\EndFor
\Statex {\it // $G_s=\{64s,\dots,64s+63\}$.}
\For{$c \gets 0$ \textbf{to} $C-1$, $s \gets 0$ \textbf{to} $p/64-1$}\label{alg:fuse-mul-begin}
    \State ${\bf Reg}_{acc} \gets ({\it acc}[q][c])_{q\in G_s}$
    \For{$\ell \gets 0$ \textbf{to} $\hat{d}-2$ \textbf{step} $2$}
        \State ${\bf Reg}_0 \gets (\tilde{W}[q][\ell][c])_{q\in G_s}$\label{alg:fuse-deq-begin}
        \State ${\bf Reg}_1 \gets (\tilde{W}[q][\ell+1][c])_{q\in G_s}$
        \State ${\bf Reg}_{w} \gets {\sf Dequant}({\bf Reg}_0, {\bf Reg}_1)$\label{alg:fuse-deq-end}
        \State ${\bf Reg}_{a} \gets (\hat{A}[q][\ell], \hat{A}[q][\ell+1])_{q\in G_s}$\label{alg:fuse-dot-begin}
        \State \textsc{VDPBF16PS}$({\bf Reg}_{acc}, {\bf Reg}_{w}, {\bf Reg}_{a})$\label{alg:fuse-dot-end}
    \EndFor
    \State $({\it acc}[q][c])_{q\in G_s} \gets {\bf Reg}_{acc}$\label{alg:fuse-store}
\EndFor
\end{algorithmic}
\end{algorithm}

\mypara{Oblivious Dequantization and Scales} To dequantize the routed bytes, we reuse the FP8 and MXFP4 lookups of KTransformers~\cite{chen2025ktransformers}, which keep the tables in registers and use each routed byte as the index of a register permutation, e.g., two \textsc{VPERMI2B} lookups turn an FP8 byte into its BF16 value. Thus, they take no branch and a fixed number of instructions. We also run the fused path with flush-to-zero and denormals-are-zero, and \textsc{VDPBF16PS} treats denormals as zero by definition~\cite{intel-sdm}. Moreover, O-MoE routes the scale bytes of all $n$ experts with {\sf Route} as well, and since the rows of a scale block share one scale, it multiplies the routed scale after accumulating the looked-up values, i.e., at the end of each tile for FP8, whose scale blocks span 128 rows, and of each slice for MXFP4, whose scale changes every 32 rows.

\mypara{GGUF Formats} For the Q4\_K and Q5\_K weights of Llama4-Maverick, O-MoE routes each block of 256 weights with its metadata and consumes it with register unpacking and integer dot products. It keeps the native Q8\_K quantization of the activations with fixed loop bounds and register selects, and since this quantizer divides by routing-dependent operands, we also time \textsc{VDIVPS} with ordinary, subnormal, and infinite operands and find no timing dependence.

\section{Details of the Evaluation}\label{app:eval-details}

\subsection{Model Configurations}\label{app:deployment}\label{app:moe-characteristics}
For our six models, Table~\ref{tab:fusion-params} lists the parameters of O-MoE, where the five models with MXFP4, FP8, and BF16 experts share the step sizes, fixed for our platform. By contrast, the Q4\_K and Q5\_K experts of Llama4-Maverick quantize every 256 weights of a column as one block, so O-MoE takes a whole block as a slice with $\hat{d}=h=256$, and sets $C=16$ and $p=64$ to keep the routed slice in the L2 cache. For decoding, we select $P$ by measuring one layer, and round $D\ge k(P-1)$ up to 64 or 128, so the dummies add $25\% \sim 50\%$ to the expert memory.%

\begin{table*}[t]
\centering
\caption{Parameters of O-MoE, which are independent of the routing indices, where Tile has $h\times C\times n$ weights and Slice has $p\times\hat{d}\times C$ weights.}
\label{tab:fusion-params}
\footnotesize
\setlength{\tabcolsep}{3.3pt}%
\begin{tabular}{llcc@{\hspace{12pt}}cccccc@{\hspace{12pt}}cccc}
\toprule
& & & & \multicolumn{6}{c}{{\sf FusedProjection} ($m>1$)} & \multicolumn{4}{c}{{\sf OramMoE} ($m=1$)} \\
\cmidrule(lr){5-10} \cmidrule(lr){11-14}
Model & Format & $n$ & $k$ & $C$ & $h$ & $p$ & $\hat{d}$ & Tile & Slice & $P$ & $D$ & $k(P-1)$ & $(n+D)/n$ \\
\midrule
DS4-Flash & MXFP4 & 256 & 6 & 32 & 128 & 256 & 16 & 512\,KiB & 64\,KiB & 11 & 64 & 60 & 1.25 \\
DS4-Base & FP8 & 256 & 6 & 32 & 128 & 256 & 16 & 1\,MiB & 128\,KiB & 11 & 64 & 60 & 1.25 \\
Qwen3-Next-80B & FP8 & 512 & 10 & 32 & 128 & 256 & 16 & 2\,MiB & 128\,KiB & 13 & 128 & 120 & 1.25 \\
Qwen3.5-122B & BF16 & 256 & 8 & 32 & 128 & 256 & 16 & 2\,MiB & 256\,KiB & 16 & 128 & 120 & 1.50 \\
Llama4-Maverick & Q4\_K/Q5\_K & 128 & 1 & 16 & 256 & 64 & 256 & 352\,KiB & 176\,KiB & 28 & 64 & 27 & 1.50 \\
MiniMax-M2.1 & FP8 & 256 & 8 & 32 & 128 & 256 & 16 & 1\,MiB & 128\,KiB & 9 & 64 & 64 & 1.25 \\
\bottomrule
\end{tabular}
\end{table*}

\mypara{Layout Switching}
The fused path stores the experts byte-major, but the ORAM keeps each expert contiguous. Thus, the first reshuffle also converts the layout, and after decoding, {\sf Route} on ${\it pos}$ restores it, which only delays a request that arrives meanwhile. Since each conversion reads and writes the experts once, as a reshuffle of every layer does, we estimate it by the measured reshuffle time of all the layers, i.e., 3.0, 5.3, 1.6, 5.2, 4.6, and 3.8 seconds on the six models. Our prototype runs the two paths in separate processes, so the times in Section~\ref{sec:eval} exclude the conversion.%

\subsection{Inputs and Measurements}\label{app:eval-settings}
All the end-to-end experiments use Wikipedia prompts with the routing of each model.
They disable prefix caching and exclude oblivious tokenization~\cite{lee2026otro} from their times. For Scan-All, Unfused, and Oblivious Expansion, we use the time of one MoE layer for all layers, since these layers share one shape and the GPU work does not depend on the CPU backend. When one layer's routed experts exceed the 450\,GiB of our CVM, at 4096 or 8192 tokens on five models, we extrapolate the layer time of Unfused and Oblivious Expansion linearly from the three largest prompts. Similarly, we add the time of SONIC on one layer to every layer of KT. SONIC runs slower at 96 threads.%

In Table~\ref{tab:breakdown}, Idle is the wait at barriers, and the top-down counters give Issue, the slots that retire an operation, and Stall, the other stalls outside memory. Moreover, we split the memory stall by the latency of the sampled loads into the DRAM loads of the experts, the $Y$ blocks, and other buffers, and those from the L2 or L3 cache, assuming each exposed stall is proportional to its latency. In Section~\ref{sec:eval-oram-ablation}, (1) and (2) use $P=11$ and $D=64$, and (3) and (4) use $P=36$ and $40$ with $D=k(P-1)$. For WaksShuffle, we run TEEMS~\cite{sasy2025teems} and only time its Waksman network, split over 96 threads by byte ranges, $1.6\times$ faster than its own plan.%

\section{Deferred Proofs}\label{app:deferred-proofs}

\mypara{Proof of Lemma~\ref{lem:route-oblivious}}\label{app:proof-route}
Algorithm~\ref{alg:route-kernel} accesses memory outside the registers only to pad $w$ and $\bar{r}$, to read $\bar{r}$ and the groups $w^{(c)}$, and to write $\tilde{w}$, at addresses that only depend on $n$, $p$, $s$, and $c$. Splitting the indices, building the opmasks, and selecting the bytes use ${\bf Reg}_a$, ${\bf K}_c$, and ${\bf Reg}_o$, which are private under Assumption~\ref{asm:adversary}. Offsets and opmasks beyond the registers are spilled to fixed addresses and reloaded in a public order. As no loop bound or branch depends on $w$ or $\bar{r}$, all inputs yield the same trace.%

\mypara{Proof of Lemma~\ref{lem:projection-oblivious}}\label{app:proof-projection}
The tasks, loop bounds, and padding only depend on the public $C$, $h$, $p$, and $\hat d$, which fix all the accesses to $W$, $S$, $A$, $\mathcal{R}$, ${\it acc}$, and $Y$. The routing indices only enter {\sf Route} for the weights and scales, which is oblivious by Lemma~\ref{lem:route-oblivious}, and the dequantization and multiplication only use registers (Appendix~\ref{app:fused-slice}). Thus, $\mathcal{R}$ only changes the values for any fixed interleaving of the tasks. Since the threads claim the tasks in a public order, each task has a fixed trace, and the instruction timing is operand-independent (Assumption~\ref{asm:adversary}), the interleaving does not depend on $\mathcal{R}$ either, even under host scheduling.

\mypara{Proof of Lemma~\ref{lem:oram-oblivious}}\label{app:proof-oram}
Consider the $P$ steps between two reshuffles. Since each step selects $k$ distinct experts and an expert's own slot enters $\mathcal{L}$ only at its first use, each step uses at most $k$ dummies, which never run out as $D\ge k(P-1)$, and appends exactly $k$ unread slots. The reshuffle draws and applies a fresh uniform permutation $\sigma$ with traces independent of $\sigma$, by the oblivious Fisher--Yates shuffle, linear scans over ${\it pos}$, and Lemma~\ref{lem:route-oblivious}. Thus, given the slots read, the remaining blocks are uniform over the unread slots, and each appended slot is uniform among them, whether its index selects a new expert or reuses one. Hence, $\mathcal{L}$ has the same distribution for all routings. Given $\mathcal{L}$, the scans over ${\it pos}$, ${\it cand}$, and $\beta$ have a fixed trace, and so does the evaluation of the listed slots, which dequantizes in registers (Appendix~\ref{app:fused-slice}). Fresh reshuffles cover all periods.

\mypara{Proof of Theorem~\ref{thm:omoe-oblivious}}\label{app:proof-omoe}
The branch of Algorithm~\ref{alg:omoe} only depends on the public $m$. For $m>1$, Lemma~\ref{lem:projection-oblivious} covers ${\sf FusedProjection}$, and the replication, activation, and weighted sum have fixed traces. For $m=1$, Lemma~\ref{lem:oram-oblivious} covers any sequence of calls to ${\sf OramMoE}$, and $\tau$ counts public invocations. Since {\sf Route} and ${\sf FusedProjection}$ keep no state and each layer keeps its own ORAM state with independent randomness and a public schedule, the traces of all layers and invocations compose into one independent of the routing indices, and also of the weights, tokens, and gating values, which only serve as operands at fixed addresses. Moreover, each layout conversion is a reshuffle or a call of {\sf Route} on ${\it pos}$, both oblivious by Lemma~\ref{lem:route-oblivious}. Finally, the work of each invocation only depends on public parameters, and so does its time under Assumption~\ref{asm:adversary}.%

\end{document}